\documentclass[a4paper,USenglish,cleveref,autoref,thm-restate]{lipics-v2021}

\usepackage{algorithm}
\usepackage{algorithmic}
\usepackage{amsfonts}
\usepackage{tikz}
\usetikzlibrary{arrows.meta,positioning,calc}
\usepackage{pgfplots}
\pgfplotsset{compat=1.18}

\newenvironment{sproof}{\begin{proof}[Proof Sketch]}{\end{proof}}
\newenvironment{proofof}[1]{\begin{proof}[Proof of #1]}{\end{proof}}

\newcommand{\URNB}{\textsc{Urn-Balance}}
\newcommand{\IRA}{\textsc{IRA}}
\newcommand{\OPT}{\mathrm{OPT}}
\newcommand{\ALG}{\mathrm{ALG}}

\title{Optimal Deterministic Matching of Reusable Resources}
\titlerunning{Optimal Deterministic Matching of Reusable Resources}

\author{Pratik Chowdhury}{Department of Computer Science and Engineering, National Institute of Technology Durgapur, India}{}{https://orcid.org/0000-0003-2705-7237}{}

\authorrunning{P. Chowdhury }

\Copyright{Pratik Chowdhury }



\category{}
\relatedversion{}

\nolinenumbers

\EventEditors{}
\EventNoEds{2}
\EventLongTitle{)}
\EventShortTitle{}
\EventAcronym{}
\EventYear{}
\EventDate{}
\EventLocation{}
\EventLogo{}
\SeriesVolume{}
\ArticleNo{26}

\begin{document}

\maketitle

\begin{abstract}
We study online bipartite matching with reusable resources, in which each offline resource has $c_i\ge1$ identical units, a matched unit returns after a fixed duration, and each arrival may request several units and accept fewer. For small inventories we give a deterministic algorithm that treats every resource as an urn whose balls return after a delay. It is $\big(1-(1+1/c)^{-c}\big)$-competitive for $c=\min_ic_i$, which is optimal for deterministic algorithms, and it extends to random durations with a loss measured by the regularity of the duration distribution. It needs no knowledge of the durations, which may differ from product to product. For unit inventories we determine the exact limit of the analysis of periodic reranking. The optimal gain function has a closed form and gives $1-\frac14e^{4/e-1}\approx0.5994$, and a matching dual measure shows that no gain function does better in this analysis. Independently and concurrently, Cheng obtained the optimal ratio $1-1/e$ for unit inventories with a common duration, using a different randomized algorithm. 
\end{abstract}

\section{Introduction}

Online bipartite matching \cite{karp1990optimal} is a central model of sequential decision making under uncertainty. The offline resources are known in advance, requests arrive one at a time, and each request must be served or rejected immediately and irrevocably, without knowledge of the requests that follow. The model and its extensions, such as AdWords and online assortment, underlie online advertising, e-commerce and many allocation platforms \cite{mehta2007adwords,mehta2013online,golrezaei2014real,huang2024survey}. An online algorithm is judged by its competitive ratio, namely the worst case, over all request sequences, of the ratio between its reward and the reward of an offline optimum that knows the whole sequence in advance.

\paragraph*{Reusable resources.} In the classical model a matched resource is consumed and never comes back. Many modern platforms instead allocate \emph{reusable} resources \cite{feng2019linear,gong2022online,delong2022online}. A rental car is returned after the rental, a cloud server is released when the job ends, a hotel room is free again after check-out, and a driver in ride hailing becomes available after the trip. A unit used at time $t$ is unavailable for a duration $l$ and then returns to the system. Reusability changes the problem in an essential way. A unit given away now is lost only for a while, so the cost of an allocation depends on the requests that arrive while the unit is away, and a unit spent on a low-value request may come back in time for a high-value one. The state of a resource is also no longer monotone. Its number of free units falls and rises again, and an adversary can let units return and then force them to be used again under unfavourable conditions. The classical analyses rely on the monotone history of a resource, and they do not carry over directly.

\paragraph*{Small inventories and multi-unit demands.} We study reusable resources with integral allocations, \emph{small inventories} and \emph{multi-unit demands}. Each product $i$ has a weight $r_i$ and holds $c_i\ge1$ identical units, and each arrival $j$ requests up to $k_j\ge1$ units from the products it is compatible with and accepts partial fulfillment. This is the situation of a rental branch with a handful of cars in each class, a data centre with a few machines of each type, or a hotel with a few rooms of each category, where one booking may ask for several units at once. Two regimes are well understood. With unit inventories every product is a single resource, and with large inventories fractional reasoning becomes accurate and the guarantee approaches $1-1/e$. Small inventories lie between the two. The units of one product interact through the order in which they leave and return, and guarantees that are designed to converge as the inventory grows need not be the best possible at an inventory of two, three or five units.

\paragraph*{Deterministic algorithms.} We pay special attention to deterministic algorithms. A deterministic rule takes the same decision on the same input, which makes it easy to implement, to reproduce and to explain to the users of a platform, and its guarantee holds on every run rather than in expectation. For non-reusable resources the deterministic picture is complete. For unweighted $b$-matching, \textsc{Balance}, which sends each request to the neighbour with the smallest used fraction, is $\big(1-(1+1/b)^{-b}\big)$-competitive, and no deterministic algorithm does better \cite{kalyanasundaram2000optimal}. This raises a natural question for reusable resources. Does reusability make the problem strictly harder for deterministic algorithms, or can the classical ratio be recovered at every inventory size, with vertex weights and multi-unit demands?

\paragraph*{State of the art.} Greedy is $1/2$-competitive for reusable resources \cite{gong2022online}, and no algorithm beats $1-1/e$ \cite{karp1990optimal}. With \emph{large} inventories, $1-1/e$ is achieved asymptotically, by inventory balancing for deterministic durations \cite{feng2019linear,feng2021online,feng2025robustness} and by fluid-guided algorithms for stochastic durations and multi-unit demand \cite{goyal2025asymptotically}. For vertex-weighted \emph{unit} inventories with a common deterministic duration, periodic reranking \cite{udwani2022periodic,delong2022online}, which redraws the ranks of all resources once per duration, is $0.589$-competitive. Independently and concurrently with this work, Cheng \cite{cheng2026achieving} showed that a randomized policy called delayed restoration attains the optimal ratio $1-1/e$ in this model. For unweighted resources with i.i.d.\ durations, \textsc{Ranking} is $0.511966$-competitive \cite{bei2026beating}. This leaves two questions. The first is the exact guarantee for deterministic algorithms with \emph{small} inventories, a few units per product, where the known bounds are tuned to converge to $1-1/e$ as the inventory grows \cite{feng2025robustness,goyal2025asymptotically} and the unit-inventory bounds do not improve with the inventory. The second is how far the analysis of periodic reranking can go, that is, the best guarantee that its charging argument can certify for any choice of its gain function.

\subsection{Our Contributions}

We close both gaps with one method, which we call \emph{LP-guided design}, and with one structural lemma about returning units.

\paragraph*{Exact guarantees for small inventories.} We give a deterministic algorithm, \URNB, that is $\alpha_c=1-(1+1/c)^{-c}$-competitive for $c=\min_ic_i$, with arbitrary vertex weights, multi-unit demands and heterogeneous inventories (Theorem~\ref{thm:main}). No deterministic algorithm does better on instances with uniform inventory $c$ (Theorem~\ref{thm:lb}), so the guarantee is tight for every $c$. Since $\alpha_c$ is exactly the optimal deterministic ratio for non-reusable $b$-matching with $b=c$, this answers the question above. For deterministic algorithms, reusability costs nothing at any inventory size, even with vertex weights and multi-unit demands. It converges to $1-1/e$ at rate $\Theta(1/c)$, the best possible rate for deterministic algorithms (Proposition~\ref{prop:rate}). The guarantee also holds when every product has its own duration, which the algorithm does not need to know (Section~\ref{sec:large}), a setting that the randomized guarantee of \cite{cheng2026achieving} does not cover. To the best of our knowledge, it is the first exact guarantee for deterministic algorithms with reusable resources at every fixed inventory size. The algorithm views each product as an urn whose balls return after a delay and discounts the weight of a product by a function $\psi$ of the number of units in use. The best $\psi$ is the unique optimum of a small LP, $\psi_c(n)=(1+1/c)^{n-c}$ (Theorem~\ref{thm:lp}).

\paragraph*{The optimal gain for periodic reranking.} We show that the analysis of periodic reranking \cite{delong2022online} holds for every admissible gain function $g$, and that the resulting guarantee $\alpha(g)$ is linear in $g$ (Theorem~\ref{main_result}). This turns the choice of the gain into an infinite-dimensional LP, which we solve in closed form. The optimal gain $g^\ast$ equals $\frac14e^{x+4/e-1}$ for $x\le\ln2$ and $\exp(1+\frac4e-x-4e^{-x})$ beyond, and it gives
\[
\alpha^\ast=1-\tfrac14e^{4/e-1}\approx0.5994
\]
(Theorem~\ref{thm:optgain}). This improves the guarantee of periodic reranking from $0.589$ to $\alpha^\ast$, also in the continuous-time model of \cite{delong2022online}. An explicit dual measure, also in closed form, shows that no gain function certifies more than $\alpha^\ast$ (Theorem~\ref{thm:optimal}). So the gain LP is solved exactly, with matching primal and dual solutions, and all proofs are analytic. This determines how far periodic reranking can be pushed by the choice of its gain. Reaching the optimal ratio $1-1/e$, as \cite{cheng2026achieving} does, requires keeping information that periodic reranking discards when it redraws all ranks.

\paragraph*{Multi-unit demands.} Splitting each arrival into simultaneous unit copies preserves the LP and its integral points (Theorem~\ref{theorem1}), so both results extend to multi-unit demands with partial fulfillment. Table~\ref{tab:bounds} and Figure~\ref{fig:compare} compare our guarantees with prior work.

\paragraph*{Random durations.} When durations are random, independent and identically distributed for each product, \URNB{} with an adjusted level function is $\big(1-(1+\kappa/c)^{-c}\big)$-competitive against the clairvoyant optimum, where $\kappa\in(0,1]$ measures how regular the durations are, and $\kappa=1$ for deterministic durations (Theorem~\ref{thm:random}). The guarantee stays above $1/2$ at small inventories when the durations are close to deterministic. This complements the results of \cite{baek2023leveraging}, which are strongest when units often return after one step, and for memoryless durations we show that no analysis of our type exceeds $1/2$ (Proposition~\ref{prop:barrier}). For weighted resources this is quantitative progress on a question of Delong et al.\ \cite{delong2022online}, whose qualitative form was settled by Bei, Tang and Wu \cite{bei2026beating}.

\paragraph*{Technique.} For non-reusable $b$-matching, the primal-dual analysis of \textsc{Balance} is a factor-revealing LP over finitely many events \cite{kalyanasundaram2000optimal,buchbinder2007online}. A product at level $n$ was matched exactly once at each of the levels $0,1,\dots,n-1$, so its dual credit is a fixed linear function of the discount. Reusability breaks this structure. Units return and levels fall, the adversary can let units return and re-draw them at low levels, and without further structure every busy unit can only be charged at level $0$. The resulting LP certifies exactly $1/2$ for every inventory, no more than greedy (Remark~\ref{rem:naive}). Our (Lemma~\ref{lem:ordered}) restores the structure. Whatever the history, the units that block an arrival were drawn inside its look-back window at levels at least $0,1,\dots,n-1$, so they carry the same credit as if the urn had been emptied one ball at a time. With this lemma the certified per-edge bound becomes a minimum, over an exhaustive family of events, of expressions that are linear in the function that shapes the algorithm. The best algorithm for the analysis is then the optimum of an LP, and a probability distribution over the events, the LP dual, certifies that no other choice does better (Proposition~\ref{prop:framework}). We apply this twice. Over urn levels it gives the \emph{urn LP}, to our knowledge the first factor-revealing LP for reusable resources whose optimum is exact and tight for every finite inventory. Over the critical ranks of periodic reranking it gives the gain LP, whose solution reduces to the delay equation $J''=J'(1-\ln J)$ and has the closed form above.

Throughout the paper we use \emph{product} and \emph{resource} interchangeably for an element of the offline set $I$, \emph{unit} for one of the $c_i$ identical units of a product, and \emph{copy} for one unit of demand of an arrival. Section~\ref{sec:model} gives the model, the LP relaxation and the copy decomposition, and Section~\ref{sec:lpframework} states the LP-guided framework. Section~\ref{sec:framework} instantiates it with urn levels, Section~\ref{sec:lb} gives matching lower bounds, and Section~\ref{sec:ira} instantiates it for periodic reranking. Omitted proofs are in the appendix.

\subsection{Related Work}

\paragraph*{Classical online matching.} \textsc{Ranking} is optimal with ratio $1-1/e$ for online bipartite matching \cite{karp1990optimal,birnbaum2008line,devanur2013randomized}, and perturbed greedy extends this to vertex weights \cite{aggarwal2011online}. For $b$-matching, \textsc{Balance} achieves $1-(1+1/b)^{-b}$, which is optimal for deterministic algorithms \cite{kalyanasundaram2000optimal,albers2024optimal}, and balancing achieves $1-1/e$ in the small-bids limit \cite{mehta2007adwords,buchbinder2007online}. Our urn LP is the reusable counterpart of the \textsc{Balance} analysis, and our gain LP is in the spirit of factor-revealing and tradeoff-revealing LPs \cite{jain2003greedy,mehta2007adwords,peng2025revisiting}. See \cite{mehta2013online,huang2024survey} for surveys.

\paragraph*{Reusable resources, adversarial arrivals.} Gong et al.\ \cite{gong2022online} showed that greedy is $1/2$-competitive, also for stochastic durations and assortments, and Baek and Wang \cite{baek2023leveraging} showed that greedy does better when usage durations are short with positive probability. For large inventories, Feng, Niazadeh and Saberi showed that inventory balancing is asymptotically $(1-1/e)$-competitive for deterministic durations \cite{feng2019linear,feng2021online}. Their batched inventory balancing \cite{feng2025robustness} is robust to inventory shocks, covers returning units with product-dependent durations, and has a finite-inventory guarantee that converges to $1-1/e$. Our \URNB{} works with the actual levels, allows product-dependent durations, and is exact and tight for every finite inventory. Goyal, Iyengar and Udwani obtained $1-1/e-O(\sqrt{\log\gamma/\gamma})$ for stochastic durations and multi-unit demand, where $\gamma$ is the ratio of inventory to demand \cite{goyal2020online,goyal2025asymptotically}. For unit inventories, periodic reranking \cite{udwani2022periodic,delong2022online} gives $0.589$, and an adaptation of online correlated selection \cite{fahrbach2020edge} gives $0.505$ \cite{delong2022online}. We keep the reranking algorithm and its coupling lemmas, and we show that its analysis is linear in the gain, solve the resulting LP exactly and prove that the solution is optimal for the analysis. Independently and concurrently, Cheng \cite{cheng2026achieving} obtained the optimal ratio $1-1/e$ for unit inventories with a common deterministic duration. His policy, delayed restoration, suspends the ranks of a resource that would have beaten a winning price and restores them exactly one duration later, and its analysis charges a request to an earlier use of a resource inside the window. He also shows a strict gain above $1-1/e$ at every fixed integer duration and the exact ratio $3/4$ for duration two. His results assume a common duration or a first-in-first-out release order, and his algorithm is randomized. Our deterministic results, including product-dependent durations, and our results for random durations concern settings that his analysis does not cover. Bei, Tang and Wu \cite{bei2026beating} showed that \textsc{Ranking} is $0.511966$-competitive for unweighted resources with i.i.d.\ durations, with a reduction giving $0.500034$ for weighted resources. Delong et al.\ \cite{delong2022online} asked whether $1/2$ can be beaten when durations are random, and Bei, Tang and Wu settled this in the affirmative \cite{bei2026beating}, with a margin above $1/2$ that is small for weighted resources. Greedy itself beats $1/2$ when units return after one step with positive probability, with ratio $\frac1{2-p}$, and $\frac{1+p}2$ for geometric durations \cite{baek2023leveraging}. For weighted resources with inventories $c\ge2$ and durations close to deterministic, Section~\ref{sec:random} gives clearly larger margins, for example $0.53$ at $c=2$ and $0.58$ at $c=10$ when a duration exceeds its usual value $l$ with probability $0.1$ and never exceeds $2l$. A single reusable resource with $k$ units and valued rental requests is studied in \cite{nekouyan2025online}.

\paragraph*{Stochastic and Bayesian models.} Reusable matching has also been studied with known adversarial arrival distributions \cite{dickerson2021allocation} and in Bayesian and dynamic assortment models \cite{feng2022bayesian,rusmevichientong2020dynamic}. Their benchmarks differ from the adversarial setting considered here, so their guarantees are not directly comparable.

\begin{table}[H]
\caption{Guarantees for online matching with reusable resources under adversarial arrivals. All rows are vertex-weighted except \textsc{Ranking} (unweighted). ``det.''\ means deterministic usage durations (identical across products for the reranking rows and for delayed restoration, and possibly different across products for \URNB), ``stoch.''\ means stochastic durations, ``i.i.d.''\ means resource-dependent i.i.d.\ durations, sampled independently for each use, which include deterministic durations as point masses, and $\gamma$ is the minimum ratio of inventory to demand. No algorithm has a worst-case guarantee above $1-1/e$, already for uniform inventories, and for deterministic algorithms with uniform inventory $c$ the sharper upper bound is $1-(1+1/c)^{-c}$ (Section~\ref{sec:lb}). The guarantee of \URNB{} is tight for deterministic algorithms (Theorem~\ref{thm:lb}).}
\label{tab:bounds}
\centering
\small
\renewcommand{\arraystretch}{1.15}
\begin{tabular}{|l|c|c|c|c|}
\hline
Algorithm & Inventory & Demand & Durations & Guarantee \\
\hline
Greedy \cite{gong2022online} & any & unit & stoch. & $1/2$ \\
Balance \cite{feng2019linear,feng2021online} & large & unit & det. & $1-1/e$ (asympt.) \\
Fluid-guided \cite{goyal2025asymptotically} & large & multi & stoch. & $1-1/e-O(\sqrt{\log\gamma/\gamma})$ \\
Corr.\ selection \cite{delong2022online} & $1$ & unit & det. & $0.505$ \\
\textsc{Ranking} \cite{bei2026beating} & $1$ & unit & i.i.d. & $0.512$ \\
Periodic reranking \cite{delong2022online} & $1$ & unit & det. & $0.5893$ \\
Delayed restoration \cite{cheng2026achieving} & $1$ & unit & det. & $1-1/e$ \\
\hline
\textbf{\URNB{} (ours)} & $c=\min_ic_i$ & multi & det. & $\mathbf{1-(1+1/c)^{-c}}$ \\
Reranking, gain $g^\ast$ (ours) & any & multi & det. & $0.5994$ \\
\hline
\end{tabular}
\end{table}

\section{Model and LP Formulation}\label{sec:model}

Let $G=(I,J;E)$ be a bipartite graph. Each offline product $i\in I$ has weight $r_i>0$ and inventory $c_i\in\mathbb Z^+$ of identical units, both known in advance. Online arrivals $J$ come in adversarial order, and we index them by arrival time, $\tau(j)=j\in[1,|J|]$. On arrival, $j$ reveals its demand $k_j\in\mathbb Z^+$ and its neighbors $N(j)=\{i:(i,j)\in E\}$. The algorithm must immediately and irrevocably give $j$ at most $k_j$ units of available products in $N(j)$, and a product may contribute several units, as long as it has that many available units. A unit drawn at time $t$ is busy at times $t,\dots,t+l-1$ and available again from $t+l$, where the duration $l\ge1$ is known. Each matched unit of product $i$ yields reward $r_i$. An arrival may receive fewer than $k_j$ units, and rewards are additive over units (\emph{partial fulfillment}). An algorithm is $\alpha$-competitive if its expected reward is at least $\alpha\cdot\OPT$ on every instance, where $\OPT$ denotes the optimal value of the LP relaxation below (which upper bounds the offline optimum).

When $c_i=1$ for all $i$, the units given to an arrival are automatically distinct products, and for $c_i\equiv k_j\equiv1$ the model is that of \cite{delong2022online}. For $c_i\ge2$ an arrival may receive several units of the same product, as in multi-server rental.

\paragraph*{LP relaxation.} Let $x_{ij}$ be the (expected) number of units of $i$ given to $j$. At any time $t$ the busy units of $i$ are exactly those drawn in $[t-l+1,t]$, so the inventory constraint is a sliding-window constraint, which gives the following LP.
\begin{equation*}
(P_1)\qquad
\begin{aligned}
\max\ &\sum_{(i,j)\in E} r_i x_{ij}\\
\text{s.t. } &\textstyle\sum_{i} x_{ij}\le k_j &&\forall j\in J,\\
&\textstyle\sum_{j:\ \tau(j)\in[s,s+l-1]} x_{ij}\le c_i &&\forall i\in I,\ s\in[1,|J|],\\
&x\ge0.
\end{aligned}
\end{equation*}
Windows that extend beyond $|J|$ are truncated to $[1,|J|]$. They are implied by earlier windows and are kept only so that every time step indexes a constraint.

\paragraph*{Copy decomposition.} Let $G'=(I,J';E')$ replace each arrival $j$ by $k_j$ unit-demand copies $j_1,\dots,j_{k_j}$ that share the timestamp $\tau(j_m)=j$, with $(i,j_m)\in E'$ iff $(i,j)\in E$. Its LP and dual are
\begin{equation*}
(P_2)\qquad
\begin{aligned}
\max\ &\sum_{(i,j')\in E'} r_i x_{ij'}\\
\text{s.t. } &\textstyle\sum_i x_{ij'}\le1 &&\forall j'\in J',\\
&\textstyle\sum_{j':\tau(j')\in[s,s+l-1]} x_{ij'}\le c_i &&\forall i\in I,\ s\in[1,|J|],\\
&x\ge0;
\end{aligned}
\end{equation*}
\begin{equation*}
(D)\qquad
\begin{aligned}
\min\ &\sum_{j'\in J'}\theta_{j'}+\sum_{i\in I}c_i\sum_{s=1}^{|J|}\lambda_{i,s}\\
\text{s.t. } &\theta_{j'}+\sum_{s=\max(1,\tau(j')-l+1)}^{\tau(j')}\lambda_{i,s}\ge r_i &&\forall (i,j')\in E',\\
&\theta,\lambda\ge0.
\end{aligned}
\end{equation*}
We write $W(j'):=[\max(1,\tau(j')-l+1),\,\tau(j')]$ for the look-back window of copy $j'$, and $\mathcal P(G)$ and $\mathcal P(G')$ for the feasible regions of $(P_1)$ and $(P_2)$.

\begin{theorem}
\label{theorem1}
$\OPT(P_1)=\OPT(P_2)$. Moreover, the aggregation map $x_{ij}=\sum_{m}x'_{ij_m}$ sends $\mathcal P(G')$ onto $\mathcal P(G)$, preserves the objective, and maps integral points to integral points. Conversely, every integral point of $\mathcal P(G)$ lifts to an integral point of $\mathcal P(G')$.
\end{theorem}
\begin{sproof}
Aggregation preserves both constraint families because the copies of $j$ share the timestamp $j$, so the window sums are unchanged. Conversely, a point of $\mathcal P(G)$ is lifted by sequentially filling the copies $j_1,j_2,\dots$ up to capacity $1$ (water filling). Since $\sum_ix_{ij}\le k_j$, at most $k_j$ copies are needed, and window sums are again unchanged. An integral $x_{ij}\in\mathbb Z_{\ge0}$ is split into $x_{ij}$ unit edges on distinct copies, which is integral. Details are in Appendix~\ref{app:decomp}.
\end{sproof}

Both online algorithms in this paper process the $k_j$ units of arrival $j$ one at a time, which is exactly running a unit-demand rule on the copies $j_1,\dots,j_{k_j}$ of $G'$ in order. We therefore analyze them on $G'$ via the following standard dual-fitting lemma.

\begin{lemma}
\label{lemma2}
Suppose an online algorithm with (expected) reward $\ALG$ admits a dual assignment $(\theta,\lambda)\ge0$ for $(D)$, possibly in expectation, such that (a) $\ALG\ge\sum_{j'}\theta_{j'}+\sum_ic_i\sum_s\lambda_{i,s}$, and (b) $\theta_{j'}+\sum_{s\in W(j')}\lambda_{i,s}\ge\alpha r_i$ for every $(i,j')\in E'$. Then $\ALG\ge\alpha\cdot\OPT$.
\end{lemma}
\begin{proof}
By (b), $(\theta/\alpha,\lambda/\alpha)$ is feasible for $(D)$, so by weak duality and Theorem~\ref{theorem1}, $\OPT\le D/\alpha\le\ALG/\alpha$, where $D$ is the dual objective of $(\theta,\lambda)$ and the last step is (a).
\end{proof}

\section{The LP-Guided Primal-Dual Framework}\label{sec:lpframework}

Primal-dual analyses of online matching split the reward of every match between the arrival and the product according to a function that also drives the algorithm. We make the choice of this function an optimization problem.

\begin{definition}[Event certificate]\label{def:certificate}
Let $\{\mathcal A_\phi\}_{\phi\in\mathcal F}$ be a family of online algorithms indexed by a \emph{shaping function} $\phi$ from a convex set $\mathcal F$, each with a dual assignment $(\theta,\lambda)\ge0$ for $(D)$, possibly in expectation, whose objective equals $\ALG$. An \emph{event certificate} is a set $\mathcal E$ of events with \emph{event bounds} $B_e:\mathcal F\to\mathbb R$, $e\in\mathcal E$, each affine in $\phi$, such that for every instance, every $\phi\in\mathcal F$ and every edge $(i,j')\in E'$ there is an event $e\in\mathcal E$ with $\theta_{j'}+\sum_{s\in W(j')}\lambda_{i,s}\ge r_i\,B_e(\phi)$.
\end{definition}

\begin{proposition}
\label{prop:framework}
Given an event certificate, consider the linear program $\max\{\alpha:\ \alpha\le B_e(\phi)\ \forall e\in\mathcal E,\ \phi\in\mathcal F\}$.
\begin{enumerate}
\item[(i)] If $(\phi,\alpha)$ is feasible, then $\mathcal A_\phi$ is $\alpha$-competitive against $(P_1)$.
\item[(ii)] If $y$ is a finitely supported probability distribution on $\mathcal E$ with $\sum_ey_eB_e(\phi)\le\alpha^\star$ for every $\phi\in\mathcal F$, then every feasible point has $\alpha\le\alpha^\star$. The same holds for every probability measure $y$ on $\mathcal E$ for which $e\mapsto B_e(\phi)$ is integrable, with the sum replaced by an integral.
\end{enumerate}
\end{proposition}
\begin{proof}
(i) Every edge satisfies $\theta_{j'}+\sum_{s\in W(j')}\lambda_{i,s}\ge r_iB_e(\phi)\ge\alpha r_i$ for some $e$, which is condition (b) of Lemma~\ref{lemma2}, and condition (a) holds with equality. (ii) $\alpha=\sum_ey_e\alpha\le\sum_ey_eB_e(\phi)\le\alpha^\star$, and likewise with integrals.
\end{proof}

The structural lemma that produces the events is problem-specific, and the rest is linear programming. In part (ii), $y$ is a dual solution of the LP and can be read as the adversary's best mix of events. Section~\ref{sec:framework} instantiates the framework with urn levels as events, and Section~\ref{sec:ira} with the critical ranks of periodic reranking.

\section{The Urn LP and \URNB}\label{sec:framework}

We instantiate the framework with urn levels as events, in three steps. First, we define a family of urn algorithms parameterized by a \emph{level profile} $\psi$. Second, a structural lemma reduces the analysis of every edge to one of $c+1$ exhaustive events, namely the level of the urn at the critical moment, each with a bound $B_n(\psi)$ that is affine in $\psi$. Third, we solve the resulting \emph{urn LP} over $(\psi,\alpha)$ in closed form with an explicit distribution over urn levels.

\subsection{Urn Algorithms}

\paragraph*{Urn view.} Think of product $i$ as an urn holding $c_i$ balls. Matching a unit of $i$ draws a ball, and the ball is out for $l$ steps and is then replaced. The \emph{level} of urn $i$ at a given moment is the number $n_i\in\{0,\dots,c_i\}$ of its balls currently out. In contrast to a P\'olya urn, where a draw reinforces the drawn color, a draw here \emph{depletes} the urn and the replacement is \emph{delayed}. This negative feedback is what reusability looks like, and it is what our accounting tracks.

\paragraph*{Level profiles.} A level profile assigns to every inventory size $c$ that occurs in the instance a non-decreasing function $\psi_c:\{0,\dots,c-1\}\to[0,1]$. We write $\psi_i:=\psi_{c_i}$. The \emph{discounted value} of product $i$ at level $n_i<c_i$ is $r_i\big(1-\psi_i(n_i)\big)$.

\begin{algorithm}[H]
\caption{$\URNB(\psi)$}\label{alg:urn}
\begin{algorithmic}[1]
\REQUIRE Products $I$ with weights $r_i$ and inventories $c_i$; duration $l$; level profile $\psi$; a fixed tie-breaking order on $I$.
\STATE $n_i\leftarrow0$ for all $i\in I$ \COMMENT{number of balls of urn $i$ that are out}
\FOR{each arrival $j=1,\dots,|J|$}
\STATE Return every unit drawn at time $j-l$: decrease the corresponding $n_i$.
\FOR{$m=1,\dots,k_j$}
\STATE $A\leftarrow\{i\in N(j):\ n_i<c_i\}$
\IF{$A=\emptyset$} \STATE \textbf{break} \ENDIF
\STATE $i^\star\leftarrow\arg\max_{i\in A} r_i\big(1-\psi_{i}(n_i)\big)$ (ties by the fixed order)
\STATE Give one unit of $i^\star$ to $j$; $n_{i^\star}\leftarrow n_{i^\star}+1$ \COMMENT{busy until time $j+l-1$}
\ENDFOR
\ENDFOR
\end{algorithmic}
\end{algorithm}

$\URNB(\psi)$ (Algorithm~\ref{alg:urn}) is deterministic and does not track copies. The copies of $G'$ are used only in the analysis, where the $m$-th iteration of the inner loop at arrival $j$ is copy $j_m$. With a constant profile it is max-weight greedy, and with equal weights, equal inventories and the profile of Theorem~\ref{thm:lp} it matches each unit to the least-depleted available urn.

\paragraph*{Dual assignment.} Initialize $\theta\equiv0$, $\lambda\equiv0$. When copy $j'$ draws a ball from urn $i$ at level $n$ (i.e.\ $n$ balls of $i$ are out just before the draw, counting balls drawn by earlier copies of the same arrival), set
\begin{equation}\label{eq:urndual}
\theta_{j'}\leftarrow r_i\big(1-\psi_i(n)\big),\qquad
\lambda_{i,\tau(j')}\leftarrow\lambda_{i,\tau(j')}+\frac{r_i\,\psi_i(n)}{c_i}.
\end{equation}
Both are non-negative because $\psi_i$ takes values in $[0,1]$.

\begin{lemma}
\label{lem:rwd}
The assignment \eqref{eq:urndual} satisfies $\sum_{j'}\theta_{j'}+\sum_ic_i\sum_s\lambda_{i,s}=\ALG$.
\end{lemma}
\begin{proof}
Each draw from urn $i$ adds $r_i(1-\psi_i)+c_i\cdot r_i\psi_i/c_i=r_i$ to the dual objective and $r_i$ to $\ALG$, and nothing else changes either side.
\end{proof}

\subsection{The Event Decomposition}

At the heart of our framework is the following combinatorial lemma, which lower-bounds the product credit accumulated in a look-back window.

\begin{lemma}
\label{lem:ordered}
Fix a copy $j'$ with $t=\tau(j')$ and a product $i$, and let $n$ be the level of urn $i$ at the moment $j'$ is processed. List the $n$ busy units of $i$ at that moment as $u_1,\dots,u_n$ in the order in which they were drawn. Then each $u_m$ was drawn at a time in $W(j')$ and at a level at least $m-1$. Consequently,
\begin{equation}\label{eq:ordered}
\sum_{s\in W(j')}\lambda_{i,s}\;\ge\;\frac{r_i}{c_i}\sum_{m=0}^{n-1}\psi_i(m).
\end{equation}
\end{lemma}
\begin{proof}
Let $u_m$ be drawn at time $s_m$. A unit drawn at time $s$ is busy exactly at times $s,\dots,s+l-1$, so $u_m$ being busy at $t$ gives $t-l+1\le s_m\le t$, i.e.\ $s_m\in W(j')$. Fix $m$ and some $m'<m$. Then $u_{m'}$ was drawn no later than $u_m$, because either $s_{m'}<s_m$, or $s_{m'}=s_m$ and $u_{m'}$ was drawn by an earlier copy of the same arrival. Since $u_{m'}$ is still busy at $t\ge s_m$ and busy periods are contiguous, $u_{m'}$ is busy at every time in $[s_{m'},t]\ni s_m$, and in the case $s_{m'}=s_m$ it was already out when $u_m$ was drawn. Hence at the moment $u_m$ was drawn, the $m-1$ units $u_1,\dots,u_{m-1}$ were all out, so its level was at least $m-1$. Since $\psi_i$ is non-decreasing, the draw of $u_m$ added at least $r_i\psi_i(m-1)/c_i$ to $\lambda_{i,s_m}$ with $s_m\in W(j')$. Summing over $m$ and dropping the remaining non-negative terms gives \eqref{eq:ordered}.
\end{proof}

Lemma~\ref{lem:ordered} is a reverse inequality in the following sense. The dual credit of a product is assigned at draw time, at levels that the adversary can try to keep low by letting units return before re-drawing them, yet the busy units at any moment always carry credit at least $\psi(0)+\dots+\psi(n-1)$, as if the urn had been emptied one ball at a time.

For a non-decreasing $\psi:\{0,\dots,c-1\}\to[0,1]$ define the partial sums $S_n(\psi):=\frac1c\sum_{m=0}^{n-1}\psi(m)$ and the \emph{event bounds}
\begin{equation}\label{eq:eventbounds}
B_n(\psi):=S_n(\psi)+1-\psi(n)\quad(0\le n<c),\qquad B_c(\psi):=S_c(\psi).
\end{equation}

\begin{lemma}
\label{lem:events}
Fix an edge $(i,j')\in E'$ and let $E_n$, $n\in\{0,\dots,c_i\}$, be the event that urn $i$ is at level $n$ when $j'$ is processed (if the inner loop stopped before reaching $j'$, all neighbors of $j$ are empty at that time step, and we take the level at the moment the loop stopped). Exactly one of the events $E_0,\dots,E_{c_i}$ occurs, and on $E_n$,
\[
\theta_{j'}+\sum_{s\in W(j')}\lambda_{i,s}\;\ge\;r_i\,B_n(\psi_i).
\]
In particular, the urn levels with the bounds $B_n$ form an event certificate (Definition~\ref{def:certificate}) for $\{\URNB(\psi)\}$.
\end{lemma}
\begin{proof}
The level is an integer in $\{0,\dots,c_i\}$, so the events partition all possibilities. If the loop stopped before $j'$, then $A=\emptyset$, so urn $i$ is empty and we are in $E_{c_i}$, with $\theta_{j'}=0$. Nothing returns within a time step, so Lemma~\ref{lem:ordered} still applies at that moment. On $E_{c_i}$ (urn empty), Lemma~\ref{lem:ordered} gives at least $r_iS_{c_i}(\psi_i)=r_iB_{c_i}(\psi_i)$. On $E_n$ with $n<c_i$, $i\in A$ at copy $j'$, so $A\ne\emptyset$ and $j'$ is matched to some $i^\star$ at level $n^\star$ with $r_{i^\star}(1-\psi_{i^\star}(n^\star))\ge r_i(1-\psi_i(n))$ by the choice of $i^\star$. Hence $\theta_{j'}\ge r_i(1-\psi_i(n))$, and with Lemma~\ref{lem:ordered} the left side is at least $r_i(S_n+1-\psi_i(n))=r_iB_n(\psi_i)$.
\end{proof}

\subsection{The Urn LP}

By Lemma~\ref{lem:events} and Proposition~\ref{prop:framework}, a level function certifies ratio $\alpha$ for inventory $c$ as soon as $\alpha\le B_n(\psi)$ for every event $n$. Since each $B_n$ is linear in $\psi$, this is a linear program, which we call the \emph{urn LP}.
\begin{equation*}
\Lambda(c)\quad
\begin{aligned}
\max\ &\alpha\\
\text{s.t. }&\alpha\le 1-\psi(n)+\tfrac1c\textstyle\sum_{m<n}\psi(m) &&(E_n),\ n=0,\dots,c-1,\\
&\alpha\le \tfrac1c\textstyle\sum_{m<c}\psi(m) &&(E_c),\\
&0\le\psi(0)\le\psi(1)\le\dots\le\psi(c-1)\le1.
\end{aligned}
\end{equation*}

For non-reusable $b$-matching, where levels only increase, these constraints underlie the analysis of \textsc{Balance} \cite{kalyanasundaram2000optimal,buchbinder2007online}, and Lemma~\ref{lem:ordered} is what makes them valid when units return.

\begin{remark}
\label{rem:naive}
Without information on the order of the draws, a busy unit can only be charged at level $0$, which replaces $S_n(\psi)$ by $\frac nc\psi(0)$ in the event bounds. The resulting LP has value exactly $\frac12$ for every $c$. Its constraints for $E_0$ and $E_c$ read $\alpha\le1-\psi(0)$ and $\alpha\le\psi(0)$, so $\alpha\le\frac12$, and $\psi\equiv\frac12$ satisfies every constraint with $\alpha=\frac12$. Lemma~\ref{lem:ordered} is therefore what lifts the certified ratio from the greedy value $\frac12$ to $\alpha_c$.
\end{remark}

\begin{theorem}
\label{thm:framework}
Suppose that for every inventory size $c$ occurring in the instance, $(\psi_c,a_c)$ is feasible for $\Lambda(c)$. Then $\URNB(\psi)$ is $\min_{c}a_c$-competitive against $(P_1)$, for arbitrary vertex weights, demands $k_j$, and heterogeneous inventories.
\end{theorem}
\begin{proof}
By Lemma~\ref{lem:events} and feasibility, every edge $(i,j')$ satisfies
\[
\theta_{j'}+\sum_{s\in W(j')}\lambda_{i,s}\ge r_i\min_nB_n(\psi_{c_i})\ge a_{c_i}r_i\ge(\min_ca_c)\,r_i,
\]
whichever event occurs. This is Proposition~\ref{prop:framework}(i) for the event certificate of Lemma~\ref{lem:events}, whose dual objective equals $\ALG$ by Lemma~\ref{lem:rwd}.
\end{proof}

The urn LP is solved exactly by averaging the event constraints with a probability distribution over the events. Define
\begin{equation}\label{eq:ydist}
y_n:=\frac1c\Big(1+\frac1c\Big)^{-(n+1)}\quad(0\le n<c),\qquad y_c:=\Big(1+\frac1c\Big)^{-c}.
\end{equation}
All $y_n$ are positive and, by the geometric series, $\sum_{n<c}y_n=1-(1+\frac1c)^{-c}$, so $\sum_{n=0}^cy_n=1$.

\begin{lemma}
\label{lem:avg}
For every function $\psi:\{0,\dots,c-1\}\to\mathbb R$,
\[
\sum_{n=0}^{c}y_n\,B_n(\psi)\;=\;\alpha_c:=1-\Big(1+\frac1c\Big)^{-c}.
\]
That is, if the level at the critical moment is drawn from the distribution $y$, the expected event bound is $\alpha_c$ for every level function.
\end{lemma}
\begin{proof}
Expanding \eqref{eq:eventbounds},
\[
\sum_{n=0}^cy_nB_n(\psi)=\sum_{n<c}y_n+\sum_{m=0}^{c-1}\psi(m)\Big(-y_m+\frac1c\sum_{n=m+1}^{c}y_n\Big).
\]
For each $m$, $\sum_{n=m+1}^{c}y_n=\sum_{n=m+1}^{c-1}\frac1c(1+\frac1c)^{-(n+1)}+(1+\frac1c)^{-c}=(1+\frac1c)^{-(m+1)}$ by the geometric series, so the coefficient of $\psi(m)$ is $-y_m+\frac1c(1+\frac1c)^{-(m+1)}=0$. The remaining term is $\sum_{n<c}y_n=\alpha_c$.
\end{proof}

\begin{theorem}
\label{thm:lp}
The optimal value of $\Lambda(c)$ is $\alpha_c=1-(1+1/c)^{-c}$, and its unique optimal level function is
\[
\psi_c(n)=\Big(1+\frac1c\Big)^{n-c},\qquad n=0,\dots,c-1.
\]
Moreover, $\psi_c$ makes all $c+1$ event constraints tight, and the distribution $y$ of \eqref{eq:ydist} is an optimal dual solution.
\end{theorem}
\begin{proof}
\emph{Upper bound.} For any feasible $(\psi,\alpha)$, Lemma~\ref{lem:avg} and Proposition~\ref{prop:framework}(ii) give $\alpha=\sum_ny_n\alpha\le\sum_ny_nB_n(\psi)=\alpha_c$.

\emph{Attainment.} $\psi_c$ is increasing with values in $[(1+\frac1c)^{-c},\frac{c}{c+1}]\subset[0,1]$, so it is admissible. Its partial sums are $S_n=\frac1c\sum_{m<n}(1+\frac1c)^{m-c}=(1+\frac1c)^{n-c}-(1+\frac1c)^{-c}$, hence $B_n(\psi_c)=S_n+1-\psi_c(n)=1-(1+\frac1c)^{-c}=\alpha_c$ for $n<c$ and $B_c(\psi_c)=S_c=\alpha_c$.

\emph{Uniqueness.} If $\psi$ attains $\alpha_c$, then $B_n(\psi)\ge\alpha_c$ for all $n$, while the $y$-weighted average equals $\alpha_c$ with all $y_n>0$. Hence $B_n(\psi)=\alpha_c$ for every $n$. The equations $B_n(\psi)=\alpha_c$ for $n<c$ read $\psi(n)=1-\alpha_c+S_n(\psi)$, which determine $\psi(0),\psi(1),\dots$ one by one, so $\psi=\psi_c$. That $y$ is a feasible and optimal solution of the dual of $\Lambda(c)$ is verified explicitly in Appendix~\ref{app:urndual}.
\end{proof}

Let $\psi^\star$ be the level profile that uses, for every inventory size $c'$, the optimal level function of Theorem~\ref{thm:lp}, i.e.\ $\psi^\star_{c'}(n)=(1+1/c')^{n-c'}$. Each product $i$ thus uses the level function $\psi^\star_{c_i}$ of its own inventory.

\begin{theorem}[Main result]\label{thm:main}
With inventories $c_i\ge1$ and multi-unit demands with partial fulfillment, $\URNB(\psi^\star)$ is deterministic and $\alpha_c$-competitive against $(P_1)$, where $c=\min_ic_i$. No level profile gives a better guarantee through Lemma~\ref{lem:events}.
\end{theorem}
\begin{proof}
For every inventory size $c'$ occurring in the instance, $(\psi^\star_{c'},\alpha_{c'})$ is feasible for $\Lambda(c')$ by Theorem~\ref{thm:lp}, so Theorem~\ref{thm:framework} shows that $\URNB(\psi^\star)$ is $\min_{c'}\alpha_{c'}$-competitive. The ratio $\alpha_{c'}$ is increasing in $c'$ because $(1+1/c')^{c'}$ is increasing, so $\min_{c'}\alpha_{c'}=\alpha_c$. The last claim is the upper bound in Theorem~\ref{thm:lp}.
\end{proof}

\begin{corollary}
\label{cor:greedy}
For $c_i\equiv1$, $\psi^\star_1\equiv1/2$, so $\URNB(\psi^\star)$ is max-weight greedy, and it is $1/2$-competitive for arbitrary vertex weights and multi-unit demands.
\end{corollary}

For example, $\alpha_1=0.5$, $\alpha_2\approx0.5556$, $\alpha_3\approx0.5781$, $\alpha_4=0.5904$, $\alpha_5\approx0.5981$, $\alpha_{10}\approx0.6145$, and $\alpha_c\to1-1/e\approx0.6321$. In particular, for every $c\ge4$ the deterministic bound exceeds the randomized $0.5893$ guarantee of periodic reranking.

\paragraph*{Continuum limit.} With $x=n/c$, the optimal level function $\psi_c(n)=(1+\frac1c)^{n-c}$ converges to $e^{x-1}$, the trade-off function of perturbed greedy and \textsc{Balance} \cite{aggarwal2011online,mehta2007adwords}, and the dual distribution $y$ converges to the density $e^{-x}$ on $[0,1)$ plus an atom $e^{-1}$ at $x=1$, whose mass on $[0,1)$ is $1-1/e$. So the urn LP is a finite-inventory discretization of the classical $1-1/e$ certificate, and $\alpha_c\uparrow1-1/e$ measures the discretization error.

\subsection{Large Inventories and Product-Dependent Durations}\label{sec:large}

Theorem~\ref{thm:main} is not only a small-inventory result. It also gives the exact rate at which deterministic algorithms approach $1-1/e$, and it holds when every product has its own duration.

\begin{proposition}\label{prop:rate}
For every $c\ge1$,
\[
1-\frac1e-\frac1{ec}\ \le\ \alpha_c\ \le\ 1-\frac1e-\frac1{6ec}.
\]
Hence \URNB{} approaches $1-1/e$ at rate $O(1/c)$, and by Theorem~\ref{thm:lb} no deterministic algorithm approaches it faster than $\Theta(1/c)$.
\end{proposition}
\begin{proof}
For $y\in(0,1]$ we have $y-\frac{y^2}2\le\ln(1+y)\le y-\frac{y^2}2+\frac{y^3}3$. With $y=1/c$ this gives $1-\frac1{2c}\le c\ln(1+\frac1c)\le1-\frac1{2c}+\frac1{3c^2}$. For the lower bound on $\alpha_c$, $(1+\frac1c)^{-c}\le e^{-1}e^{1/(2c)}\le e^{-1}(1+\frac1c)$, since $e^x\le1+2x$ on $[0,\frac12]$ by convexity, with equality at $x=0$ and $e^{1/2}<2$. For the upper bound, $(1+\frac1c)^{-c}\ge e^{-1}e^{1/(2c)-1/(3c^2)}\ge e^{-1}\big(1+\frac1{2c}-\frac1{3c^2}\big)\ge e^{-1}\big(1+\frac1{6c}\big)$, where the last step uses $\frac1{3c^2}\le\frac1{3c}$ for $c\ge1$. Both bounds follow from $\alpha_c=1-(1+\frac1c)^{-c}$.
\end{proof}

\paragraph*{Product-dependent durations.} Suppose that product $i$ has its own deterministic duration $l_i$. We replace $l$ by $l_i$ in the window constraints of $i$ in $(P_1)$, $(P_2)$ and $(D)$, and in the window $W(j')$ of every edge of $i$. The proofs of Theorem~\ref{theorem1}, Lemma~\ref{lemma2}, Lemma~\ref{lem:rwd}, the ordered-level lemma and Lemma~\ref{lem:events} use the duration only through the windows of the product at hand, so Theorem~\ref{thm:main} holds verbatim with $\alpha_c=1-(1+1/c)^{-c}$ for $c=\min_ic_i$. \URNB{} only observes which units are in use, so it needs neither the durations nor the horizon. Periodic reranking uses a common duration as its period, and we keep that assumption for it.

\paragraph*{Comparison.} Inventory balancing is asymptotically $(1-1/e)$-competitive for deterministic durations that may differ across products \cite{feng2019linear,feng2021online}, and batched inventory balancing has a finite-inventory guarantee that converges to $1-1/e$ \cite{feng2025robustness}. Theorem~\ref{thm:lb} applies to every deterministic algorithm, including deterministic balancing rules, so on instances with uniform inventory $c$ no such rule has a better guarantee than $\alpha_c$, which \URNB{} attains. Fluid-guided algorithms reach $1-1/e-O(\sqrt{\log\gamma/\gamma})$ in the more general model with stochastic durations \cite{goyal2025asymptotically}. For deterministic durations, Proposition~\ref{prop:rate} gives the faster rate $O(1/c)$, and with partial fulfillment the guarantee does not depend on the size of the demands.

\subsection{Random Durations}\label{sec:random}

We now let durations be random. Every time a unit of product $i$ is drawn, its duration is drawn independently from a distribution $F_i$ on $\{1,2,\dots\}$, independently of the arrivals and of the algorithm, and a unit drawn at time $s$ with duration $D$ is busy at times $s,\dots,s+D-1$. The durations may differ across products but do not depend on the arrival, which is necessary for constant guarantees \cite{gong2022online,goyal2025asymptotically}. We compare with the \emph{clairvoyant} optimum, which knows the arrival sequence in advance and observes every duration when the unit returns. Write $\bar F_i(u):=\Pr[D>u]$ for $D\sim F_i$, and consider the expected LP on copies
\begin{align*}
(P_E)\qquad\max\ &\sum_{(i,j')}r_ix_{ij'}\\
\text{s.t.}\ &\sum_ix_{ij'}\le1 &&\forall j',\\
&\sum_{j':\,\tau(j')\le t}x_{ij'}\,\bar F_i\big(t-\tau(j')\big)\le c_i &&\forall i,t .
\end{align*}
If $x_{ij'}$ is the probability that the clairvoyant gives copy $j'$ to $i$, then the left side of the second constraint is the expected number of busy units of $i$ at time $t$, because a duration is independent of the decision to draw the unit. So $x$ is feasible, and $(P_E)$ upper-bounds the clairvoyant optimum, as in \cite{gong2022online,goyal2025asymptotically}. For $D,D'$ independent with law $F_i$, define the \emph{regularity} of $F_i$ as
\[
\kappa_i\ :=\ \inf_{a\ge0:\ \bar F_i(a)>0}\ \Pr\big[D'\ge D-a\ \big|\ D>a\big]\ \in(0,1].
\]
It is the probability that a fresh unit drawn now is still busy when a unit of age $a$ returns, in the worst case over $a$. Deterministic durations have $\kappa_i=1$.

\begin{theorem}\label{thm:random}
Let $\alpha_c(\kappa):=1-(1+\kappa/c)^{-c}$, and run \URNB{} with $\psi_i(n)=(1+\kappa_i/c_i)^{n-c_i}$. Then
\[
\mathbb E[\URNB]\ \ge\ \sum_i\alpha_{c_i}(\kappa_i)\,\OPT^E_i\ \ge\ \min_i\alpha_{c_i}(\kappa_i)\cdot\mathbb E[\text{clairvoyant}],
\]
where $\OPT^E_i$ is the part of the optimum of $(P_E)$ collected by product $i$. For deterministic durations this is Theorem~\ref{thm:main}, and the guarantee exceeds $1/2$ if and only if $\kappa_i>c_i(2^{1/c_i}-1)$ for every $i$.
\end{theorem}
\begin{proof}
The dual of $(P_E)$ asks for $\theta,\lambda\ge0$ with $\theta_{j'}+\sum_{t\ge\tau(j')}\lambda_{i,t}\bar F_i(t-\tau(j'))\ge\beta r_i$ for every edge, and its objective is $\sum\theta+\sum_{i,t}c_i\lambda_{i,t}$. When copy $j'$ draws a unit of $i$ at level $n$ and the unit has duration $D$, set $\theta_{j'}=r_i(1-\psi_i(n))$ and add $r_i\psi_i(n)/c_i$ to $\lambda_{i,\tau(j')+D-1}$, the constraint at the last busy step of the unit. We use the expected values of these variables, so the objective equals $\mathbb E[\URNB]$, and dual feasibility needs to hold only in expectation.

Fix an edge $(i,j')$ with $t=\tau(j')$, and let $n$ be the level of urn $i$ when $j'$ is processed, which is determined by the history up to $t$. If $n<c_i$, then $j'$ takes a neighbor of price at least $r_i(1-\psi_i(n))$, so $\theta_{j'}\ge r_i(1-\psi_i(n))$. Every unit $u$ that is busy at $t$, drawn at time $t-a_u$ with duration $D_u>a_u$, placed its credit at time $t-a_u+D_u-1\ge t$, so it enters the constraint of $(i,j')$ with weight $\bar F_i(D_u-1-a_u)=\Pr[D'\ge D_u-a_u\mid D_u]$. Given the history up to $t$, $D_u$ is distributed as $D$ conditioned on $D>a_u$, because durations are independent and the history reveals only that $u$ has not returned. Hence the expected weight of $u$ is at least $\kappa_i$. The level part of the proof of Lemma~\ref{lem:ordered} uses only that busy periods are intervals, so the busy units at $t$ were drawn at levels at least $0,1,\dots,n-1$. Together,
\[
\mathbb E\Big[\theta_{j'}+\sum_{t'\ge t}\lambda_{i,t'}\bar F_i(t'-t)\ \Big|\ \text{history up to }t\Big]\ \ge\ r_i\Big((1-\psi_i(n))\mathbf 1\{n<c_i\}+\kappa_i S_n(\psi_i)\Big).
\]
For $\psi_i(n)=(1+\kappa_i/c_i)^{n-c_i}$ the right side is the same for all $n$, since $\psi_i(n+1)-\psi_i(n)=\kappa_i\psi_i(n)/c_i$, and it equals $r_i(1-(1+\kappa_i/c_i)^{-c_i})=r_i\alpha_{c_i}(\kappa_i)$ at $n=0$ and at $n=c_i$. Multiplying the edge inequalities of each product $i$ by an optimal solution of $(P_E)$ and summing, as in the proof of Lemma~\ref{lemma2} but with the constant $\alpha_{c_i}(\kappa_i)$ of product $i$, gives the first inequality, and the second follows because $(P_E)$ upper-bounds the clairvoyant. Finally $\alpha_c(\kappa)>1/2$ if and only if $(1+\kappa/c)^c>2$.
\end{proof}

\paragraph*{Examples.} If $D=l$ with probability $1-\varepsilon$ and $D=L$ with probability $\varepsilon$, for some $l<L\le2l$, then $\kappa=1-\varepsilon+\varepsilon^2\ge\frac34$, attained at age $a=0$. Since $c(2^{1/c}-1)<\frac34$ for $c\ge5$, \URNB{} beats $1/2$ for every such distribution once $c\ge5$, and for $c=2$ it does so whenever $\varepsilon\le0.2$. If $D$ is geometric with $\bar F(u)=q^u$, then by memorylessness $\kappa=\sum_{r\ge1}(1-q)q^{r-1}q^{r-1}=\frac1{1+q}$. For such durations greedy is already $\frac{2-q}2$-competitive \cite{baek2023leveraging}, so our guarantee is useful in the complementary regime of durations that are close to deterministic, where a unit rarely returns after a single step and the guarantee $\frac1{2-p}$ of \cite{baek2023leveraging}, with $p=\min_i\Pr[D_i=1]$, stays at $1/2$. If $\kappa$ is not known, the level function $\psi_c$ of Theorem~\ref{thm:main} still gives at least $\kappa\,\alpha_c$, since every event bound is then at least $\kappa$ times its deterministic value.

\paragraph*{Where this approach stops.} The proof places the credit of each unit at its return. More generally, a unit with duration $D$ may split its credit over the constraints of $(P_E)$ at times $s+t$ with weights $\varphi_D(t)\ge0$, $\sum_t\varphi_D(t)=1$, and a blocked edge at age $a$ then receives $\kappa(\varphi):=\inf_a\mathbb E[\sum_{t\ge a}\varphi_D(t)\bar F(t-a)\mid D>a]$ per unit of credit. Memoryless durations show the limit of this charging.

\begin{proposition}\label{prop:barrier}
If $\bar F(u)=q^u$, then $\kappa(\varphi)\le\frac1{1+q}$ for every placement $\varphi$, and the placement at the return attains it. In particular, for $q>1/\ln2-1\approx0.443$ no placement makes the guarantee $\alpha_c(\kappa)$ of Theorem~\ref{thm:random} exceed $1/2$, for any $c$.
\end{proposition}
\begin{proof}
At age $0$ the requirement reads $\mathbb E[\sum_t\varphi_D(t)q^t]\ge\kappa$. Multiplying the requirement at age $a$ by $\Pr[D>a]=q^a$ and summing over $a$ gives
\[
\mathbb E\Big[\sum_t\varphi_D(t)\sum_{a\le\min(t,D-1)}q^{t-a}\Big]\ \ge\ \kappa\,\mathbb E[D]\ =\ \frac{\kappa}{1-q}.
\]
Since $\sum_{a\le t}q^{t-a}\le(1-q^{t+1})/(1-q)$, this yields $\mathbb E[\sum_t\varphi_D(t)(1-q^{t+1})]\ge\kappa$. Adding $q$ times the first inequality gives $1=\mathbb E[\sum_t\varphi_D(t)]\ge(1+q)\kappa$. The return placement has $\kappa=\frac1{1+q}$ by the example above. Finally $\alpha_c(\kappa)<1-e^{-\kappa}$, and $1-e^{-\kappa}\le\frac12$ whenever $\kappa\le\ln2$, that is, whenever $q\ge1/\ln2-1$.
\end{proof}

The barrier concerns this way of charging against $(P_E)$, not \URNB{} itself, and memoryless durations are not hard for the problem, since greedy beats $1/2$ for them \cite{baek2023leveraging}. A unit drawn just before a blocked arrival is about as likely to return before an optimal unit drawn at that arrival as after it, and no placement of its credit hides this. Going beyond it requires a benchmark tighter than $(P_E)$ or a charging that moves credit between units.

\section{Lower Bounds}\label{sec:lb}

\begin{theorem}
\label{thm:lb}
For every $c\ge1$ and $\varepsilon>0$, no deterministic online algorithm is $(\alpha_c+\varepsilon)$-competitive for the problem with uniform inventories $c_i\equiv c$, even with unit weights, unit demands $k_j\equiv1$, and the benchmark being the integral offline optimum.
\end{theorem}
\begin{proof}
Choose $l>|J|$. Then no unit ever returns, and the problem is exactly online $b$-matching with $b=c$, for which Kalyanasundaram and Pruhs \cite{kalyanasundaram2000optimal} show that no deterministic algorithm is better than $\big(1-(1+1/b)^{-b}\big)$-competitive. Since the LP value is at least the integral optimum, the bound also holds against $(P_1)$.
\end{proof}

Instances with uniform inventory $c$ have $\min_ic_i=c$. Theorems~\ref{thm:main} and~\ref{thm:lb} therefore show that $\alpha_c$ is the best guarantee that a deterministic algorithm can achieve as a function of the minimum inventory $c=\min_ic_i$, and that \URNB{} attains it for every inventory profile.

\begin{proposition}
\label{prop:randub}
For every $c\ge1$ and $\varepsilon>0$, no randomized online algorithm is $(1-1/e+\varepsilon)$-competitive for the problem with uniform inventories $c_i\equiv c$, even with unit weights and unit demands.
\end{proposition}
\begin{sproof}
Take $l>|J|$, replace each offline vertex of a classical instance by a product with $c$ units, and each online vertex by $c$ identical arrivals. The expected allocation of any randomized algorithm, divided by $c$, is an online fractional matching for the classical instance, and no online fractional algorithm is better than $(1-1/e+o(1))$-competitive \cite[Theorem~A.4]{huang2024survey}. Full proof in Appendix~\ref{app:randub}.
\end{sproof}

\section{Periodic Reranking with an LP-Designed Gain Function}\label{sec:ira}

For small $c$ the deterministic bound $\alpha_c$ is below the randomized guarantee of periodic reranking. We show that periodic reranking carries over to our model, and then we apply the same LP-guided design to its gain function. Instead of the exponential family $g_\beta(x)=e^{\beta(x-1)}$ used in \cite{delong2022online}, we optimize the factor-revealing bound over \emph{all} admissible gain functions. This improves the guarantee of periodic reranking from $0.589$ to $\alpha^\ast=1-\frac14e^{4/e-1}\approx0.5994$ with a closed-form gain, and we show that $\alpha^\ast$ is exactly the best guarantee that this analysis can certify for any gain function. Both directions are proved analytically.

\paragraph*{Unit expansion.} Replace each product $i$ by $c_i$ unit-inventory products $i^{(u)}$, $u=1,\dots,c_i$, each with weight $r_i$ and the same neighbors as $i$. Call the result $\widehat G$.

\begin{lemma}
\label{lem:expansion}
$\OPT(\widehat G)=\OPT(G)$, and any online allocation on $\widehat G$ induces an online allocation on $G$ with the same reward.
\end{lemma}
\begin{proof}
Given $x$ feasible for $(P_1)$ on $G$, set $\hat x_{i^{(u)}j}=x_{ij}/c_i$. Each unit-product's window sums are at most $c_i/c_i=1$, and the objective is unchanged. Conversely, aggregating over $u$ maps feasible points of $\widehat G$ to feasible points of $G$ with the same objective. For the second claim, at any time the busy unit-products $i^{(u)}$ number at most $c_i$, so drawing a unit of $i$ whenever an algorithm on $\widehat G$ uses some $i^{(u)}$ is feasible on $G$.
\end{proof}

By Lemma~\ref{lem:expansion} and Theorem~\ref{theorem1}, it suffices to analyze unit-inventory products and unit-demand copies sharing a timestamp. Throughout this section we work on the unit expansion, so every product has $c_i=1$ and the dual $(D)$ has objective $\sum_{j'}\theta_{j'}+\sum_i\sum_s\lambda_{i,s}$.

\paragraph*{Admissible gain functions.} A gain function $g:[0,1]\to[0,1]$ is \emph{admissible} if it is continuous, strictly increasing, and $g(1)=1$. Write $I(x):=\int_0^xg(t)\,dt$ and define
\begin{equation}\label{eq:alphag}
\Phi_g(x,b):=1-g(x)+(1-b)\,I(x)+I(b),\qquad
\alpha(g):=\min_{x,b\in[0,1]}\Phi_g(x,b).
\end{equation}

\begin{theorem}
\label{main_result}
On the unit expansion, the reranking algorithm \IRA{} (Algorithm~\ref{algo1}) with any admissible gain function $g$ is $\alpha(g)$-competitive in our model. For the exponential family $g_\beta(x)=e^{\beta(x-1)}$, $\beta\in(0,1]$, this gives $\alpha(g_\beta)=\min\{1-e^{-\beta},F^*(\beta)\}$, where $c_\beta:=(1-e^{-\beta})/\beta$ and
\[F^*(\beta):=\frac{c_\beta-e^{-\beta}}{\beta}-\frac{c_\beta}{\beta}\ln c_\beta ;\]
in particular $\alpha(g_1)=1-\frac2e-\left(1-\frac1e\right)\ln\left(1-\frac1e\right)\approx0.5542$ and $\alpha(g_{0.89})\approx0.5893$, the guarantee of \cite{delong2022online}.
\end{theorem}

\paragraph*{Why synchronized copies, not staggered ones.} A multi-unit arrival cannot be replaced by $k_j$ unit arrivals at \emph{different} time steps, because staggering would shift return times past $j+l$ and misalign the reranking boundaries $j\equiv1\pmod l$. The decomposition of Theorem~\ref{theorem1} avoids this by keeping all copies at timestamp $j$, which is why the analysis below goes through essentially unchanged.

\paragraph*{Continuous time.} Our guarantees also hold in the continuous-time unit-demand model of \cite{delong2022online}, with arbitrary real arrival times, a common duration $d$, and reranking at the start of every period of length $d$. Lemma~\ref{lem:continuous} in Appendix~\ref{app:continuous} shows that every finite instance of that model can be discretized into an instance of our model with the same order of arrivals, the same reranking periods and exactly the same pairs of conflicting allocations. The discretization preserves the LP relaxation, the feasible allocations and the run of \IRA{} for every realization of the ranks, so all guarantees for \IRA{} transfer, and they improve the guarantee of periodic reranking in the model of \cite{delong2022online}.

\subsection{Algorithm}
\IRA{} redraws i.i.d.\ ranks $u_i\sim U[0,1]$ every $l$ arrivals and, within a period, serves each copy greedily by the perturbed value $r_i(1-g(u_i))$, exactly as periodic reranking \cite{delong2022online}. Reranking every $l$ steps is natural because a product can be matched at most once in any window of $l$ steps, so within a period the problem behaves like non-reusable matching, while drawing fresh ranks prevents a single unlucky rank from blocking a product across periods.

\begin{algorithm}[H]
\caption{Iterative Reranking Algorithm (\IRA) on the unit expansion}\label{algo1}
\begin{algorithmic}[1]
\REQUIRE Unit-inventory products $I$, duration $l$, an admissible gain function $g$.
\STATE Initialize $ready[i]\leftarrow1$ and draw $u_i\sim U[0,1]$ for all $i\in I$
\FOR{each arrival $j=1,\dots,|J|$}
\IF{$j>1$ and $j\equiv1\pmod l$}
\STATE Redraw i.i.d.\ ranks $u_i\sim U[0,1]$ for all $i\in I$
\ENDIF
\STATE $N^+_t(j)\leftarrow\{i\in N(j): ready[i]\le j,\ r_i(1-g(u_i))>0\}$
\STATE Let $M_j$ be the $\min(k_j,|N^+_t(j)|)$ products of $N^+_t(j)$ with the largest $r_i(1-g(u_i))$
\STATE Match $j$ to every $i\in M_j$ and set $ready[i]\leftarrow j+l$
\ENDFOR
\end{algorithmic}
\end{algorithm}

\paragraph*{What is new in our analysis.} \IRA{} follows the periodic reranking principle of \cite{delong2022online}, which extends \textsc{Ranking} \cite{karp1990optimal} and perturbed greedy \cite{aggarwal2011online} to reusable products by redrawing all ranks every $l$ steps. Building on the rank coupling and the three-region partition of the previous-period rank (Lemmas~\ref{Le_3} to~\ref{Le_8}), our analysis makes three advances. First, it holds for every admissible gain function, not only for the exponential family. Second, Lemma~\ref{lem:reduction} shows that the resulting guarantee depends on $g$ only through the two-variable function $\Phi_g$, which is linear in $g$, so the best gain is the solution of a linear program. Third, we solve this gain LP exactly. Theorem~\ref{thm:optgain} gives the optimal gain in closed form, which surpasses $0.589$, and Theorem~\ref{thm:optimal} gives a matching dual measure, so no gain function does better in this analysis.

\subsection{Analysis}
\IRA{} partitions time into periods. The period of copy $j'$ is $a(j')=\lceil\tau(j')/l\rceil$, and a dummy period $0$ makes $a'(j'):=a(j')-1$ well defined. Product $i$ receives a fresh rank $u_i^{(a)}\sim U[0,1]$ in each period $a$. Let $\mathcal V$ be the full rank history and $\mathcal V'$ the history without $i$'s ranks in $a(j')$ and $a'(j')$, and write $b=u_i^{(a(j'))}$ and $b'=u_i^{(a'(j'))}$. Because a unit matched in period $a(j')-2$ or earlier has returned before period $a(j')$ starts, the availability of $i$ at $j'$ depends on $i$'s ranks only through $(b,b')$.

\paragraph*{Dual assignment.} Let $g$ be an admissible gain function. Conditioned on $\mathcal V$, whenever copy $j'$ is matched to product $i$, set
\begin{align}
\lambda_{i,\tau(j')}(\mathcal V) &= r_i\, g\big(u_i^{(a(j'))}\big),\label{eq1}\\
\theta_{j'}(\mathcal V) &= r_i\big(1-g\big(u_i^{(a(j'))}\big)\big),\label{eq2}
\end{align}
and leave all other variables at zero. The deterministic dual is $\theta_{j'}=\mathbb E_{\mathcal V}[\theta_{j'}(\mathcal V)]$, $\lambda_{i,s}=\mathbb E_{\mathcal V}[\lambda_{i,s}(\mathcal V)]$.

\begin{lemma}\label{Le_3}
The assignment \eqref{eq1} and \eqref{eq2} satisfies condition (a) of Lemma~\ref{lemma2} with equality.
\end{lemma}
\begin{sproof}
Each matched copy contributes $r_i(1-g)+r_ig=r_i$ to the dual objective, and taking expectations gives the claim. See Appendix~\ref{app:Le3}.
\end{sproof}

\begin{lemma}\label{lemma4}
Suppose that for every edge $(i,j')\in E'$ and every realization of $\mathcal V'$,
\begin{equation}
\mathbb E_{b,b'}\Big[\theta_{j'}(\mathcal V)+\sum_{s\in W(j')}\lambda_{i,s}(\mathcal V)\ \Big|\ \mathcal V'\Big]\ge\alpha r_i.\label{eq3}
\end{equation}
Then condition (b) of Lemma~\ref{lemma2} holds with the same $\alpha$.
\end{lemma}
\begin{proof}
Take expectation over $\mathcal V'$ and use linearity, which gives
\[
\theta_{j'}+\sum_{s\in W(j')}\lambda_{i,s}=\mathbb E_{\mathcal V'}\big[\mathbb E_{b,b'}[\,\cdot\mid\mathcal V']\big]\ge\alpha r_i .
\]
\end{proof}

Let $\mathrm{IRA}(b,b')$ denote the run with $i$'s two relevant ranks set to $(b,b')$ and all other ranks given by $\mathcal V'$, with duals $\theta_{j'}(b,b')$, $\lambda_{i,s}(b,b')$. For a copy $m$, let $W_m(b,b')$ be the set of available products when $m$ is processed, and $W_m(1,b')$ the set in the baseline run where $i$'s current-period rank is $1$ (so its perturbed value is $r_i(1-g(1))=0$ and it is never selected in the current period). Let
\[
V_m(b'):=\max\Big\{r_{i'}\big(1-g(u_{i'}^{(a(m))})\big):\ i'\in W_m(1,b')\setminus\{i\},\ (i',m)\in E'\Big\}
\]
(with $V_m(b'):=0$ if the set is empty). Since $u\mapsto r_i(1-g(u))$ is continuous and strictly decreasing from $r_i(1-g(0))$ to $0$, the equation $r_i(1-g(u))=V_m(b')$ has a unique solution $u\in[0,1]$ whenever $0<V_m(b')\le r_i(1-g(0))$, and we define the critical rank $u_c^m(b')$ to be this solution. In the remaining cases we set
\begin{equation}\label{eq_uc}
u_c^m(b'):=1\ \text{ if } V_m(b')=0,\qquad u_c^m(b'):=0\ \text{ if } V_m(b')>r_i(1-g(0)).
\end{equation}
In every case $r_i(1-g(u_c^m))\le V_m(b')$, and $r_i(1-g(b))>V_m(b')$ for every $b<u_c^m$, so $i$ strictly beats every baseline alternative at $m$ exactly when $b<u_c^m$.

\begin{lemma}\label{Le_5}
Fix $b'$ and write $u_c=u_c^{j'}(b')$. For every $b\in[0,1]$,
(1) $\theta_{j'}(b,b')\ge r_i(1-g(u_c))$, and
(2) if $i\in W_{j'}(1,b')$, then $\sum_{s\in W(j')}\lambda_{i,s}(b,b')\ge\mathbf 1\{b<u_c\}\,r_ig(b)$.
\end{lemma}
\begin{sproof}
(1) By induction over the copies of the current period, $W_m(1,b')\setminus\{i\}\subseteq W_m(b,b')$. Hence the best baseline alternative at $j'$ is still available in the run $(b,b')$, and the product matched to $j'$ has at least its value $V_{j'}(b')\ge r_i(1-g(u_c))$. (2) If $b<u_c$ and $i$ were never matched in the current period before $j'$, both runs would coincide up to $j'$, where $i$ would strictly beat every alternative. So $i$ is matched at some copy of the period up to $j'$, and all of these lie in $W(j')$. See Appendix~\ref{app:Le5}.
\end{sproof}

\begin{lemma}\label{Le_6}
Fix $b'$ with $i\notin W_{j'}(1,b')$. For every $b\in[0,1]$, $\sum_{s\in W(j')}\lambda_{i,s}(b,b')\ge r_ig(b')$.
\end{lemma}
\begin{sproof}
In the baseline $i$ is never selected in the current period, so it was matched in the preceding period within $W(j')$ using rank $b'$, and the runs $(1,b')$ and $(b,b')$ agree before the current period. See Appendix~\ref{app:Le6}.
\end{sproof}

\begin{lemma}\label{Le_7}
If $i$ is matched to copy $m^\star$ in the preceding period under $b'=b^\star$, then for every $b'\le b^\star$ it is matched to $m^\star$ or to an earlier copy of that period.
\end{lemma}
\begin{sproof}
Lowering $b'$ raises $i$'s perturbed value. If $i$ were still unmatched at $m^\star$, the two runs would coincide up to $m^\star$, where $i$ would now be selected. See Appendix~\ref{app:Le7}.
\end{sproof}

\begin{lemma}\label{Le_8}
There are thresholds $0\le b_1\le b_2\le1$, determined by the instance, the edge $(i,j')$ and $\mathcal V'$, with the following properties. (1) For $b'\in(b_2,1]$, $i$ is unmatched in $a'(j')$, $i\in W_{j'}(1,b')$ and $u_c^{j'}(b')=u_c^{j'}(1)$. (2) For $b'\in(b_1,b_2)$, $i$ is matched in $a'(j')$ but has not returned at $\tau(j')$, and $u_c^{j'}(b')\le u_c^{j'}(1)$. (3) For $b'\in[0,b_1)$, $i$ is matched in $a'(j')$ early enough to have returned, so $i\in W_{j'}(1,b')$. Boundary points have measure zero.
\end{lemma}
\begin{sproof}
Define, with the default $0$ for an empty set,
\begin{align*}
b_2&=\sup\{b':\ i\text{ is matched in }a'(j')\},\\
b_1&=\sup\{b'\le b_2:\ i\text{ is matched at some }m^\star\text{ with }\tau(j')-\tau(m^\star)\ge l\}.
\end{align*} By Lemma~\ref{Le_7}, both conditions are downward closed in $b'$, giving the three intervals. Part (1) follows by coupling with the run $(1,1)$, part (2) by the containment $W_m(1,1)\setminus\{i\}\subseteq W_m(1,b')$, and part (3) by Lemma~\ref{Le_7}. See Appendix~\ref{app:Le8}.
\end{sproof}

\begin{lemma}\label{Le_9}
Let $g$ be admissible, $b_1\le b_2$ the thresholds of Lemma~\ref{Le_8}, $x:=u_c^{j'}(1)$, and $m(g):=\min_{u\in[0,1]}\big(1-g(u)+I(u)\big)$. Then
\[
\mathbb E_{b,b'}\Big[\theta_{j'}(b,b')+\sum_{s\in W(j')}\lambda_{i,s}(b,b')\Big]\ge r_i\,f_g(b_1,b_2,x),
\]
\begin{multline*}
f_g(b_1,b_2,x):=I(b_2)-I(b_1)+(1-g(x))(1-b_1)\\
+(1-b_2)\,I(x)+b_1\,m(g).
\end{multline*}
Hence \eqref{eq3} holds with $\alpha=\min_{0\le b_1\le b_2\le1,\ x\in[0,1]}f_g(b_1,b_2,x)$.
\end{lemma}
\begin{sproof}
Condition on the region of $b'$ from Lemma~\ref{Le_8} and apply Lemmas~\ref{Le_5} to~\ref{Le_8} in each region. In the recovered region the bound is $r_i\big(1-g(u)+I(u)\big)$ for $u=u_c^{j'}(b')$, which is at least $r_im(g)$. See Appendix~\ref{app:Le9}.
\end{sproof}

The three-variable bound collapses to the two-variable function $\Phi_g$ of \eqref{eq:alphag}, which turns Lemma~\ref{Le_9} into an event certificate.

\begin{lemma}
\label{lem:reduction}
For every admissible $g$ and all $0\le b_1\le b_2\le1$, $x\in[0,1]$, there is $(x',b)\in[0,1]^2$ with $f_g(b_1,b_2,x)\ge\Phi_g(x',b)$. Hence the events $(x,b)\in[0,1]^2$ with the bounds $\Phi_g(x,b)$, which are affine in $g$, form an event certificate for $\{\IRA_g\}$, and
\[
\min_{0\le b_1\le b_2\le1,\ x\in[0,1]}f_g(b_1,b_2,x)=\alpha(g).
\]
\end{lemma}
\begin{proof}
Since $g$ is increasing, $I$ is convex, so $b_1\mapsto f_g(b_1,b_2,x)$ is concave on $[0,b_2]$ and $f_g\ge\min\{f_g(0,b_2,x),f_g(b_2,b_2,x)\}$. First, $f_g(0,b_2,x)=\Phi_g(x,b_2)$. Second, $f_g(b_2,b_2,x)=(1-b_2)\Phi_g(x,0)+b_2\,m(g)\ge\min\{\Phi_g(x,0),\Phi_g(u,0)\}$, where $u$ minimizes $1-g(u)+I(u)=\Phi_g(u,0)$. Finally, $f_g(0,b,x)=\Phi_g(x,b)$ for all $(x,b)$, so $\min f_g=\min\Phi_g=\alpha(g)$.
\end{proof}

\begin{proofof}{Theorem~\ref{main_result}}
By Lemmas~\ref{Le_3}, \ref{lemma4}, \ref{Le_9} and~\ref{lem:reduction}, Proposition~\ref{prop:framework}(i) applies with $\alpha=\alpha(g)$. For $g_\beta$ with $\beta\le1$, $u\mapsto1-g(u)+I(u)$ has derivative $g'(u)(1/\beta-1)\ge0$, so $m(g_\beta)=1-g_\beta(0)$ and $f_{g_\beta}$ coincides with the bound of \cite{delong2022online}, whose minimum equals $0.5893$ at $\beta=0.89$ \cite{delong2022online}.
\end{proofof}

\subsection{The Optimal Gain Function}\label{sec:gain}

Theorem~\ref{main_result} turns the choice of $g$ into an optimization problem, namely to maximize $\alpha(g)$ over admissible $g$. The constraints $\alpha\le\Phi_g(x,b)$ are linear in $g$, so after discretizing $g$ this is a linear program, the \emph{gain LP}, in the same spirit as the urn LP of Section~\ref{sec:framework}. A related LP over the gain-sharing function was used in \cite{peng2025revisiting} for \textsc{Ranking} with random arrivals. Its solution has a clean structure. For $x\le\ln2$ the binding constraint is $b=0$, which forces $g(x)=1-\alpha+I(x)$, i.e.\ $g(x)=(1-\alpha)e^x$. Past $\ln2$ the binding $b$ moves away from $0$ and the optimal $g$ grows more slowly. We now solve this problem exactly.

\paragraph*{The exact optimum.} Equalizing $\min_b\Phi_g(x,b)=\alpha$ for every $x$ gives $g=(1-\alpha)e^x$ on $[0,\ln2]$ and, beyond $\ln2$, the delay equation $g'(x)=g(x)\big(1-b^*(x)\big)$ with $g(b^*(x))=I(x)$. This equation reduces to the autonomous equation $J''=J'(1-\ln J)$ for $J=I/(1-\alpha)$ and has an explicit solution, which leads to the following gain. Theorem~\ref{thm:optgain} verifies it directly. Let
\[
\alpha^\ast:=1-\tfrac14e^{4/e-1}\approx0.599394,\qquad q^\ast:=1-\alpha^\ast=\tfrac14e^{4/e-1},\qquad \eta(x):=2-4e^{-x},
\]
and
\[
g^\ast(x):=\begin{cases}q^\ast e^{x}, & 0\le x\le\ln2,\\[2pt] \exp\!\big(1+\tfrac4e-x-4e^{-x}\big), & \ln2\le x\le1.\end{cases}
\]
The two pieces agree at $x=\ln2$, where both equal $2q^\ast$, and $g^\ast(1)=1$. The function $\eta$ is increasing, with $\eta(\ln2)=0$ and $\eta(1)=2-4/e\approx0.5285<\ln2$. Let $b^\ast(x):=0$ for $x\le\ln2$ and $b^\ast(x):=\eta(x)$ for $x\ge\ln2$.

\begin{theorem}
\label{thm:optgain}
$g^\ast$ is admissible, and $\Phi_{g^\ast}(x,b)\ge\alpha^\ast$ for all $x,b\in[0,1]$, with equality if and only if $b=b^\ast(x)$. In particular $\alpha(g^\ast)=\alpha^\ast$, so \IRA{} with gain $g^\ast$ is $\alpha^\ast$-competitive.
\end{theorem}
\begin{proof}
 The first piece is increasing. The exponent $1+\frac4e-x-4e^{-x}$ of the second piece has derivative $4e^{-x}-1>0$ on $[0,1]$, since $e^{-x}\ge e^{-1}>\frac14$. Hence $g^\ast$ is continuous and strictly increasing with $g^\ast(1)=1$.

 For $x\le\ln2$, $I(x)=q^\ast(e^x-1)$, so $I(\ln2)=q^\ast$. For $x\ge\ln2$ we claim $I(x)=q^\ast e^{\eta(x)}$. Both sides equal $q^\ast$ at $x=\ln2$, and the derivative of the right side is $q^\ast e^{\eta(x)}\eta'(x)=\frac14e^{4/e-1}e^{2-4e^{-x}}\cdot4e^{-x}=g^\ast(x)$.

 Fix $x$ and write $c=I(x)$. The function $b\mapsto\Phi_{g^\ast}(x,b)=1-g^\ast(x)+c-\big(bc-I(b)\big)$ is strictly convex, with derivative $g^\ast(b)-c$, so it has a unique minimizer. If $x\le\ln2$, then $c=q^\ast(e^x-1)\le q^\ast=g^\ast(0)$, the derivative is non-negative, the minimizer is $b=0$, and
\[
\Phi_{g^\ast}(x,0)=1-q^\ast e^x+q^\ast(e^x-1)=1-q^\ast=\alpha^\ast .
\]
If $x\ge\ln2$, then $c=q^\ast e^{\eta(x)}$ with $0\le\eta(x)\le\eta(1)<\ln2$, so $c=g^\ast(\eta(x))$ and the minimizer is $b=\eta(x)$. There $I(\eta(x))=q^\ast(e^{\eta(x)}-1)=c-q^\ast$, and
\[
\Phi_{g^\ast}(x,\eta(x))=1-g^\ast(x)+\big(1-\eta(x)\big)c+c-q^\ast=\alpha^\ast-g^\ast(x)+c\,\big(2-\eta(x)\big)=\alpha^\ast,
\]
because $c\,(2-\eta(x))=q^\ast e^{\eta(x)}\cdot4e^{-x}=g^\ast(x)$. Hence $\min_b\Phi_{g^\ast}(x,b)=\alpha^\ast$ for every $x$, attained exactly at $b=b^\ast(x)$, and Theorem~\ref{main_result} gives the competitive ratio.
\end{proof}

The bound of Theorem~\ref{thm:optgain} is flat, i.e.\ every critical rank $x$ is a worst case. This is the primal side of complementary slackness, and it suggests the dual certificate. Let $\eta_1:=\eta(1)=2-4/e$, and let $\mu$ be the measure on the events $(x,b)\in[0,1]^2$ that consists of a density $f$ on the curve $\{(x,b^\ast(x)):x\in[0,1]\}$ and an atom of mass $q^\ast$ at $(1,\eta_1)$, where
\begin{equation}\label{eq:mu}
f(x):=\begin{cases}e^{-1-x}\Big(4-\dfrac{4-e}{2-x}\Big), & 0\le x<\eta_1,\\[8pt] (4-e)\,e^{-1-x}, & \eta_1\le x\le\ln2,\\[4pt] \big(1-\tfrac e4\big)\,e^{-3}\,e^{x+4e^{-x}}, & \ln2\le x\le1.\end{cases}
\end{equation}
The density is positive, because $\frac{4-e}{2-x}\le\frac{4-e}{2-\eta_1}=\frac{(4-e)e}4<4$ for $x<\eta_1$, and it is continuous at $\ln2$, where both expressions equal $\frac{4-e}{2e}$.

\begin{theorem}
\label{thm:optimal}
$\mu$ is a probability measure, and $\int\Phi_g\,d\mu=\alpha^\ast$ for every admissible $g$. Consequently $\alpha(g)\le\alpha^\ast$ for every admissible $g$, and $g^\ast$ is an optimal gain function for the analysis of Theorem~\ref{main_result}.
\end{theorem}
\begin{sproof}
The average $\int\Phi_g\,d\mu$ is affine in $g$, and every admissible $g$ is a mixture of the step gains $h_s=\mathbf 1\{t\ge s\}$ with total weight $g(1)=1$, so it suffices to show that $G(s):=\int\Phi_{h_s}\,d\mu$ does not depend on $s$. On each of the intervals $(0,\eta_1)$, $(\eta_1,\ln2)$ and $(\ln2,1)$, $G'(s)$ is a linear expression in $f$, and the three pieces of \eqref{eq:mu} are exactly the solutions of the linear differential equations that make it vanish, with the atom fixing the boundary value at $s=1$. Hence $G$ is constant. Since $\Phi_{g^\ast}=\alpha^\ast$ on the support of $\mu$ by Theorem~\ref{thm:optgain}, the constant equals $\alpha^\ast$, and the same identity shows that $\mu$ has total mass $1$. Then $\alpha(g)\le\int\Phi_g\,d\mu=\alpha^\ast$ by Proposition~\ref{prop:framework}(ii). The full proof is in Appendix~\ref{app:optimal}.
\end{sproof}

\begin{proposition}
\label{prop:limit}
For every admissible $g$, $\alpha(g)\le\alpha^\ast$, and $\alpha(g^\ast)=\alpha^\ast$. Hence the best guarantee that the per-edge analysis of Theorem~\ref{main_result} can certify is exactly $\alpha^\ast=1-\frac14e^{4/e-1}$.
\end{proposition}
\begin{proof}
The upper bound is Theorem~\ref{thm:optimal}, and the equality is Theorem~\ref{thm:optgain}.
\end{proof}

Hence the gain LP of periodic reranking is solved exactly, with matching primal and dual solutions in closed form, and further progress for periodic reranking beyond $\alpha^\ast$ requires an analysis that couples several edges at once. The source of the improvement is visible in the per-edge bound $\min_b\Phi_g(x,b)$ as a function of the critical rank $x$. For the exponential gain $g_{0.89}$ this bound equals $0.5893$ only at $x=0$ and $x=1$ and rises to about $0.637$ in between, so most of the slack is wasted. The optimal gain starts slightly lower, $g^\ast(0)=q^\ast\approx0.401$ against $g_{0.89}(0)\approx0.411$, and it spreads the slack so that the bound equals $\alpha^\ast$ for every $x$.

\subsection{Comparison of the Guarantees}

\begin{figure}[H]
\centering
\includegraphics[width=0.9\textwidth]{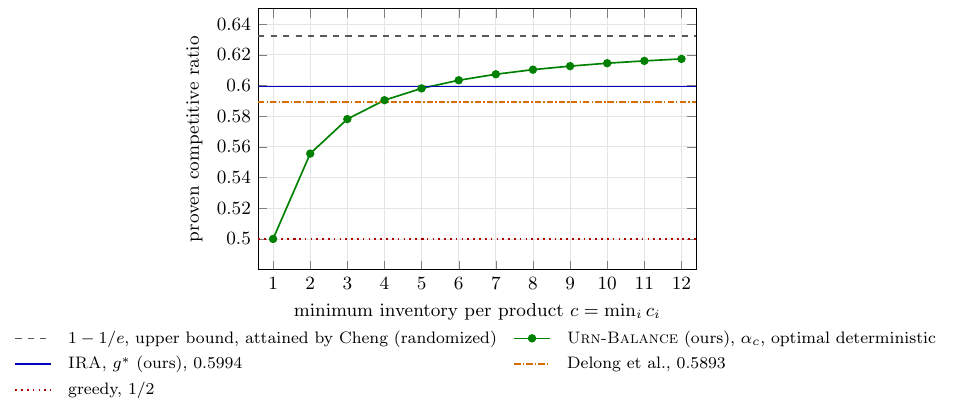}
\caption{Proven worst-case guarantees as a function of the minimum inventory $c=\min_ic_i$, all evaluated from closed-form theorems. \URNB{} attains $\alpha_c=1-(1+1/c)^{-c}$ (Theorem~\ref{thm:main}), which is the best possible for deterministic algorithms (Theorem~\ref{thm:lb}). \IRA{} with the optimal gain attains $\alpha^\ast\approx0.5994$ for every $c$ (Theorem~\ref{thm:optgain}), against $0.5893$ for the exponential gain of \cite{delong2022online}. No algorithm exceeds $1-1/e$, which the randomized policy of \cite{cheng2026achieving} attains for unit inventories with a common duration.}
\label{fig:compare}
\end{figure}

Figure~\ref{fig:compare} compares the guarantees proved in this paper with greedy, with \cite{delong2022online} and with the randomized ratio $1-1/e$ of \cite{cheng2026achieving}. For deterministic algorithms \URNB{} is optimal at every inventory, and it overtakes periodic reranking with the optimal gain at $c=6$.

\section{Conclusion}\label{sec:conclusion}

We introduced LP-guided design for online matching with reusable resources. The ordered-level lemma reduces the primal-dual analysis to finitely many events, so the best algorithm for the analysis is the optimum of an LP, and its dual certifies optimality. This yields \URNB, whose ratio $1-(1+1/c)^{-c}$ is exact and best possible for deterministic algorithms at every inventory size, holds for product-dependent durations without knowing them, and extends to random durations through their regularity. The same method determines the exact limit $\alpha^\ast\approx0.5994$ of the analysis of periodic reranking, with a matching dual certificate. All guarantees hold for multi-unit demands with partial fulfillment.

Two questions remain the most important to us. The ratio $1-1/e$ is now known for unit inventories with a common duration \cite{cheng2026achieving}, and it is open whether it extends to product-dependent or random durations. For random durations, Proposition~\ref{prop:barrier} shows that no way of spreading the credit of a unit over its own use gives more than $1/2$ for geometric durations with $q>1/\ln2-1$, so such an extension needs credit that depends on more than the use of a single unit.

\bibliography{refs}

\appendix

\section{Proof of Theorem~\ref{theorem1}}\label{app:decomp}
\emph{Aggregation.} Given $x'\in\mathcal P(G')$, set $x_{ij}=\sum_{m=1}^{k_j}x'_{ij_m}$. Then $\sum_ix_{ij}=\sum_m\sum_ix'_{ij_m}\le k_j$, and since $\tau(j_m)=\tau(j)$,
\[
\sum_{j:\tau(j)\in[s,s+l-1]}x_{ij}=\sum_{j':\tau(j')\in[s,s+l-1]}x'_{ij'}\le c_i .
\] The objective is preserved because rewards depend only on $i$. Hence $\OPT(G)\ge\OPT(G')$.

\emph{Lifting.} Given $x\in\mathcal P(G)$, process the edges of $j$ in any order and pour the mass $x_{ij}$ into copies $j_1,j_2,\dots$, filling each copy to total mass $1$ before moving to the next. Since $\sum_ix_{ij}\le k_j$, all mass fits into the $k_j$ copies, so $\sum_ix'_{ij_m}\le1$ and $\sum_mx'_{ij_m}=x_{ij}$. Window sums are unchanged because all copies share timestamp $j$, and the objective is unchanged. Hence $\OPT(G')\ge\OPT(G)$.

\emph{Integrality.} If $x_{ij}\in\mathbb Z_{\ge0}$ for all $i$, give each of the $x_{ij}$ units of $i$ its own copy of $j$. Then at most $\sum_ix_{ij}\le k_j$ copies are used and every $x'_{ij_m}\in\{0,1\}$. Aggregation of an integral $x'$ is integral.

\section{Omitted Proofs for the Urn LP and the Lower Bounds}\label{app:urn}

\subsection{The dual of the urn LP}\label{app:urndual}
We write $\Lambda(c)$ in standard form, with the dual variable of each constraint in brackets.
\begin{align*}
\max\ \ &\alpha\\
\text{s.t. }\ &\alpha+\psi(n)-\tfrac1c\textstyle\sum_{m<n}\psi(m)\le1 &&[y_n\ge0],\quad n=0,\dots,c-1,\\
&\alpha-\tfrac1c\textstyle\sum_{m<c}\psi(m)\le0 &&[y_c\ge0],\\
&\psi(m)-\psi(m+1)\le0 &&[\mu_m\ge0],\quad m=0,\dots,c-2,\\
&\psi(c-1)\le1 &&[\nu\ge0],\\
&\psi\ge0,\ \alpha\ \text{free}.
\end{align*}
Its dual is
\begin{align*}
\min\ \ &\textstyle\sum_{n=0}^{c-1}y_n+\nu\\
\text{s.t. }\ &\textstyle\sum_{n=0}^{c}y_n=1,\\
&y_m-\tfrac1c\textstyle\sum_{n=m+1}^{c}y_n+\mu_m-\mu_{m-1}+\nu\,\mathbf 1[m=c-1]\ge0,\quad m=0,\dots,c-1,\\
&y,\mu,\nu\ge0,
\end{align*}
where the equality is the column of $\alpha$ (a free variable), the $m$-th inequality is the column of $\psi(m)$, and $\mu_{-1}=\mu_{c-1}:=0$.

\begin{proposition}
The vector $y$ of \eqref{eq:ydist} together with $\mu\equiv0$ and $\nu=0$ is feasible for the dual, its objective value is $\alpha_c$, and $(\psi_c,\alpha_c)$ and $(y,0,0)$ are a pair of optimal primal and dual solutions satisfying complementary slackness.
\end{proposition}
\begin{proof}
\emph{Feasibility.} Clearly $y,\mu,\nu\ge0$. Write $q:=(1+\frac1c)^{-1}$, so $y_n=\frac1cq^{n+1}$ for $n<c$ and $y_c=q^c$. Since $\frac1c\cdot\frac{q}{1-q}=1$,
\[
\sum_{n=0}^{c-1}y_n=\frac1c\,q\,\frac{1-q^c}{1-q}=1-q^c,
\qquad\text{so}\qquad\sum_{n=0}^cy_n=1 .
\]
For each $m\in\{0,\dots,c-1\}$, the same computation gives
\[
\sum_{n=m+1}^{c}y_n=\frac1c\,q^{m+2}\,\frac{1-q^{c-m-1}}{1-q}+q^c=q^{m+1}-q^c+q^c=q^{m+1},
\]
hence $y_m-\frac1c\sum_{n=m+1}^cy_n=\frac1cq^{m+1}-\frac1cq^{m+1}=0$, and every $\psi$-column constraint holds with equality.

\emph{Objective.} $\sum_{n<c}y_n+\nu=1-q^c=1-(1+\frac1c)^{-c}=\alpha_c$.

\emph{Optimality.} By Theorem~\ref{thm:lp}, $(\psi_c,\alpha_c)$ is primal feasible with value $\alpha_c$. Equal primal and dual values imply that both are optimal (weak duality). Complementary slackness holds because all event constraints are tight at $\psi_c$ (Theorem~\ref{thm:lp}), the constraints with multipliers $\mu,\nu$ have zero multipliers, and every $\psi$-column dual constraint is tight. Since every $y_n>0$, complementary slackness also forces every optimal primal solution to make all event constraints tight, which is the uniqueness argument of Theorem~\ref{thm:lp}.
\end{proof}

The dual has a direct reading, namely that $y$ is a probability distribution over the urn-level events $E_0,\dots,E_c$, and the column constraints with equality say that the $y$-average of the event bounds $B_n(\psi)$ does not depend on $\psi$ (Lemma~\ref{lem:avg}). An adversary who could choose the level at the critical moment at random from $y$ would hold every level function to exactly $\alpha_c$.

\subsection{Proof of Proposition~\ref{prop:randub}}\label{app:randub}
Let $A$ be a randomized online algorithm and fix $c$. Consider a classical instance $H$ of unweighted online bipartite matching with offline vertices $1,\dots,n$ and online vertices $1,\dots,T$ arriving in this order, where online vertex $t$ has neighborhood $N_t\subseteq[n]$. Its \emph{replica} $H^c$ is the following instance of our problem. Products $1,\dots,n$ have $c$ units each and unit weights, the duration is $l>cT$, so that no unit is ever returned, and the arrivals come in $T$ rounds, where round $t$ consists of $c$ arrivals of demand $1$, each adjacent to $N_t$.

Let $X_{i,t}$ be the number of units of product $i$ that $A$ gives to the arrivals of round $t$ in $H^c$, and $z_{i,t}:=\mathbb E[X_{i,t}]/c$, the expectation being over the random choices of $A$. Then $z_{i,t}=0$ for $i\notin N_t$, $\sum_iz_{i,t}\le1$ because round $t$ has $c$ arrivals of demand $1$, and $\sum_tz_{i,t}\le1$ because product $i$ has $c$ units. Since $A$ is online, the distribution of its decisions in round $t$ depends only on $N_1,\dots,N_t$, so $z_{\cdot,t}$ is a function of $N_1,\dots,N_t$. Hence $H\mapsto z$ is a deterministic online fractional matching algorithm for classical instances, with value $\sum_{i,t}z_{i,t}=\mathbb E[A(H^c)]/c$. Every matching of $H$ yields an allocation of value $c$ times its size in $H^c$, so $\OPT(H^c)\ge c\,\OPT(H)$.

By \cite[Theorem~A.4]{huang2024survey}, which extends the upper-triangular construction of \cite{karp1990optimal} to fractional algorithms, every deterministic online fractional matching algorithm has competitive ratio at most $1-1/e+o(1)$ as the instance size grows. So for every $\varepsilon>0$ there is a classical instance $H$ with $\sum_{i,t}z_{i,t}<(1-1/e+\varepsilon)\,\OPT(H)$. For this $H$,
\[
\mathbb E[A(H^c)]=c\sum_{i,t}z_{i,t}<(1-1/e+\varepsilon)\,c\,\OPT(H)\le(1-1/e+\varepsilon)\,\OPT(H^c),
\]
and the LP value of $(P_1)$ is at least $\OPT(H^c)$. Hence $A$ is not $(1-1/e+\varepsilon)$-competitive. The instance $H^c$ has uniform inventory $c$, unit weights and unit demands.

\subsection{Proof of Theorem~\ref{thm:lb}}\label{app:lb}
With $l>|J|$ no unit ever returns, so an instance with uniform inventory $c$, unit weights and unit demands is exactly an instance of online $b$-matching with $b=c$, in which each offline vertex can be matched at most $c$ times and each online vertex at most once. Kalyanasundaram and Pruhs \cite{kalyanasundaram2000optimal} show that for every deterministic online algorithm and every $\varepsilon>0$ there is such an instance on which the algorithm obtains at most $(1-(1+1/c)^{-c}+\varepsilon)$ times the integral optimum. The LP value $(P_1)$ is at least the integral optimum, so the same instance shows that the algorithm is not $(\alpha_c+\varepsilon)$-competitive against $(P_1)$.

\section{Omitted Proofs for the Gain Function}\label{app:gain}

Throughout, $g$ is admissible, $I(x)=\int_0^xg$, $K(c):=\max_{b\in[0,1]}\big(bc-I(b)\big)$ and $\Psi_g(x):=\min_b\Phi_g(x,b)=1-g(x)+I(x)-K(I(x))$, so that $\alpha(g)=\min_{x\in[0,1]}\Psi_g(x)$.

\subsection{Proof of Theorem~\ref{thm:optimal}}\label{app:optimal}
We use the notation of Section~\ref{sec:gain}. For a bounded measurable $h$ on $[0,1]$ let $\Phi_h(x,b):=1-h(x)+\int_0^1h(t)\big[(1-b)\mathbf 1\{t<x\}+\mathbf 1\{t<b\}\big]dt$, which agrees with \eqref{eq:alphag} for $h=g$, and $A(h):=\int\Phi_h\,d\mu$. Then $A(h)=\mu([0,1]^2)+\Lambda(h)$ with $\Lambda$ linear in $h$.

\emph{Step 1, reduction to step gains.} For $s\in[0,1]$ let $h_s(t):=\mathbf 1\{t\ge s\}$ and $G(s):=A(h_s)$. An admissible $g$ satisfies $g(t)=g(0)\,h_0(t)+\int_{(0,1]}h_s(t)\,d\kappa(s)$ for every $t$, where $\kappa$ is the Lebesgue--Stieltjes measure of $g$ on $(0,1]$, and the weights sum to $g(0)+\kappa((0,1])=g(1)=1$. Since $\Lambda$ is linear, Fubini's theorem gives $A(g)=g(0)\,G(0)+\int_{(0,1]}G(s)\,d\kappa(s)$. So if $G$ is constant, equal to $G_0$, then $A(g)=G_0$ for every admissible $g$.

\emph{Step 2, the function $G$.} Since $\Phi_{h_s}(x,b)=1-\mathbf 1\{x\ge s\}+(1-b)(x-s)^++(b-s)^+$,
\begin{multline*}
G(s)=\int_0^1f(x)\Big[1-\mathbf 1\{x\ge s\}+\big(1-b^\ast(x)\big)(x-s)^++\big(b^\ast(x)-s\big)^+\Big]dx\\
+q^\ast\Big[(1-\eta_1)(1-s)+(\eta_1-s)^+\Big].
\end{multline*}
The integrand is bounded, and for every $x\ne s$ it is continuous in $s$, so $G$ is continuous on $[0,1]$ by dominated convergence. Let $\xi(s):=\ln\frac4{2-s}$, so that $\eta(\xi(s))=s$. Since $b^\ast$ is non-decreasing with $b^\ast(1)=\eta_1$ and $b^\ast(x)<\eta_1$ for $x<1$, the set $\{x:b^\ast(x)>s\}$ equals $(\xi(s),1]$ for $s<\eta_1$ and is empty for $s\ge\eta_1$. On each of the open intervals $(0,\eta_1)$, $(\eta_1,\ln2)$ and $(\ln2,1)$, $f$ is continuous, and differentiating under the integral gives
\begin{gather*}
G'(s)=f(s)-R(s)-S(s),\qquad\text{where}\\
R(s):=\int_s^1f(x)\big(1-b^\ast(x)\big)dx+q^\ast(1-\eta_1),\\
S(s):=\mathbf 1\{s<\eta_1\}\Big(q^\ast+\int_{\xi(s)}^1f(x)\,dx\Big).
\end{gather*}
Here the term $f(s)$ comes from $-\mathbf 1\{x\ge s\}$, the term $R$ from $(x-s)^+$ and from the atom, and the term $S$ from $(b^\ast(x)-s)^+$ and from the atom.

\emph{Step 3, $G$ is constant.} We show $f=R+S$ on each interval.
\begin{itemize}
\item On $[\ln2,1]$, $S=0$ and $1-b^\ast(x)=4e^{-x}-1$. The third piece of \eqref{eq:mu} satisfies $f'(x)=(1-4e^{-x})f(x)=-(1-b^\ast(x))f(x)=R'(x)$, and $f(1)=(1-\frac e4)e^{-3}e^{1+4/e}=(1-\frac e4)e^{4/e-2}$, while $q^\ast(1-\eta_1)=\frac14e^{4/e-1}(\frac4e-1)=(1-\frac e4)e^{4/e-2}$. So $f(1)=R(1)$, and hence $f=R$ on $[\ln2,1]$.
\item On $[\eta_1,\ln2]$, $S=0$ and $b^\ast=0$. The second piece satisfies $f'=-f=R'$, and $f(\ln2)=R(\ln2)$ by the previous case, since $f$ is continuous at $\ln2$. So $f=R$ on $[\eta_1,\ln2]$.
\item On $[0,\eta_1)$, $b^\ast=0$ and $\xi'(s)=\frac1{2-s}$. Using $e^{\xi(s)}=\frac4{2-s}$ and $4e^{-\xi(s)}=2-s$ in the third piece, $f(\xi(s))=(1-\frac e4)e^{-3}\frac4{2-s}e^{2-s}=\frac{(4-e)e^{-1-s}}{2-s}$. Hence
\[
(R+S)'(s)=-f(s)-f(\xi(s))\,\xi'(s)=-f(s)-\frac{(4-e)e^{-1-s}}{(2-s)^2},
\]
and the first piece satisfies the same equation, since $\frac{d}{ds}\big(-\frac{4-e}{2-s}\big)=-\frac{4-e}{(2-s)^2}$. At the right end, $\xi(s)\to1$ as $s\uparrow\eta_1$, so $R(s)+S(s)\to R(\eta_1)+q^\ast=f(\eta_1)+q^\ast$ by the previous case. With $e^{-1-\eta_1}=e^{4/e-3}$ and $\frac{4-e}{2-\eta_1}=\frac{(4-e)e}4$,
\[
\lim_{s\uparrow\eta_1}f(s)=e^{4/e-3}\Big(4-e+\frac{e^2}4\Big)=(4-e)e^{4/e-3}+\tfrac14e^{4/e-1}=f(\eta_1)+q^\ast .
\]
So $f=R+S$ on $[0,\eta_1)$.
\end{itemize}
Hence $G'=0$ on each open interval, and since $G$ is continuous, it is constant on $[0,1]$.

\emph{Step 4, the constant and the total mass.} Let $D:=\int_0^1f$ and $G_0:=G(1)$. At $s=1$ the bracket in the integral equals $1$ for $x<1$ and the atom contributes $0$, so $G_0=D$. On the other hand, the support of $\mu$ consists of the points $(x,b^\ast(x))$ and $(1,\eta_1)=(1,b^\ast(1))$, where $\Phi_{g^\ast}=\alpha^\ast$ by Theorem~\ref{thm:optgain}. By Step~1,
\[
G_0=A(g^\ast)=\alpha^\ast\,\mu([0,1]^2)=\alpha^\ast(D+q^\ast).
\]
Thus $D=\alpha^\ast(D+q^\ast)$, and with $q^\ast=1-\alpha^\ast$ we obtain $D=\alpha^\ast$. Hence $\mu([0,1]^2)=D+q^\ast=1$, so $\mu$ is a probability measure, and $A(g)=G_0=\alpha^\ast$ for every admissible $g$.

\emph{Step 5, conclusion.} For every admissible $g$,
\[
\alpha(g)=\min_{x,b}\Phi_g(x,b)\le\int\Phi_g\,d\mu=\alpha^\ast .
\]
This is Proposition~\ref{prop:framework}(ii) for the event certificate of Lemma~\ref{lem:reduction}, with the probability measure $\mu$.

The measure $\mu$ has a direct reading, as the adversary's optimal mix of events. It puts the events with $b=0$ on the first phase $x\le\ln2$ and the events $(x,\eta(x))$ on the second phase, and its atom of mass $q^\ast$ at $x=1$ reflects the constraint $g(1)=1$. Complementary slackness holds, since $\Phi_{g^\ast}=\alpha^\ast$ on the support of $\mu$.

\section{Omitted Proofs for \IRA{}}\label{app:ira}
All statements in this appendix are on the unit expansion, so every product has a single unit. Since $g$ is continuous and strictly increasing and the ranks are independent and uniform, two perturbed values are equal only on a set of rank vectors of probability zero, which does not affect any expectation. On that set we break ties in favor of $i$.

\subsection{Proof of Lemma~\ref{Le_3}}\label{app:Le3}
For a fixed $\mathcal V$, every matched copy $(i,j')$ contributes $r_i(1-g)+r_ig=r_i$ to $\sum_{j'}\theta_{j'}(\mathcal V)+\sum_{i,s}\lambda_{i,s}(\mathcal V)$, and unmatched copies contribute $0$, so the dual objective equals the reward of $\mathrm{IRA}(\mathcal V)$. Taking expectations over $\mathcal V$ gives (a) with equality.

\subsection{Proof of Lemma~\ref{Le_5}}\label{app:Le5}
Let $\sigma(j')$ be the copies of the current period up to $j'$, in processing order.

\emph{Containment.} We show $W_m(1,b')\setminus\{i\}\subseteq W_m(b,b')$ for all $m\in\sigma(j')$ by induction, for every $b'$ and every $b$. The two runs differ only in the rank of $i$ in the current period, so they have identical histories at the start of the period. Suppose the containment holds at $m$, and let $x$ be the product selected at $m$ in $(1,b')$, if any. In $(1,b')$, $i$ has perturbed value $r_i(1-g(1))=0$ and is never selected in the current period, so $x\ne i$ and $x\in W_m(b,b')$. If the containment failed after $m$, the run $(b,b')$ would select at $m$ some $z\ne i$ with $z\in W_m(1,b')$ and $z\ne x$. The products $x$ and $z$ have the same perturbed values and the same priorities in both runs, the baseline prefers $x$ to $z$, and $x$ is available in $(b,b')$, so $(b,b')$ also prefers $x$ to $z$, a contradiction. No product matched within the current period returns before its end, and returns of products matched before the period are identical in both runs, so the containment persists to $m+1$.

\emph{Part (1).} If $V_{j'}(b')=0$, then $u_c=1$ and the claim is $\theta_{j'}\ge0$. Otherwise let $x^\star\in W_{j'}(1,b')\setminus\{i\}$ be the baseline alternative of value $V_{j'}(b')>0$. By the containment, $x^\star$ is available at $j'$ in $(b,b')$, so $j'$ is matched in $(b,b')$ to a product whose perturbed value is at least that of $x^\star$. By the dual assignment \eqref{eq2}, $\theta_{j'}(b,b')$ equals the perturbed value of the product matched to $j'$, so $\theta_{j'}(b,b')\ge V_{j'}(b')\ge r_i(1-g(u_c))$, where the last inequality holds in each case of the definition of $u_c$.

\emph{Part (2).} The claim is trivial if $b\ge u_c$. Let $b<u_c$, assume $i\in W_{j'}(1,b')$, and suppose that $i$ is not matched to any $m\in\sigma(j')$ in $(b,b')$. The two runs differ only in the perturbed value of $i$, and $i$ is selected in neither of them before $j'$, so by induction they select the same product at every $m\in\sigma(j')$ before $j'$, and $W_{j'}(b,b')=W_{j'}(1,b')$. In particular $i$ is available at $j'$ in $(b,b')$, and its value satisfies $r_i(1-g(b))>V_{j'}(b')$, so it strictly beats every alternative and is selected at $j'$, a contradiction. Hence $i$ is matched in $(b,b')$ to some $m\in\sigma(j')$. Since $m$ and $j'$ lie in the same period of length $l$, $\tau(m)\in W(j')$, and the match sets $\lambda_{i,\tau(m)}(b,b')=r_ig(b)$.

\subsection{Proof of Lemma~\ref{Le_6}}\label{app:Le6}
In $(1,b')$, $i$ has perturbed value $0$ throughout the current period and is never selected there. So $i\notin W_{j'}(1,b')$ means $i$ was matched in the preceding period at some copy $m^*$ with $\tau(m^*)\in W(j')$, using rank $b'$. The runs $(1,b')$ and $(b,b')$ coincide before the current period, so the same match occurs in $(b,b')$ and sets $\lambda_{i,\tau(m^*)}(b,b')=r_ig(b')$.

\subsection{Proof of Lemma~\ref{Le_7}}\label{app:Le7}
Let $b'_1<b'_2=b^\star$ and suppose that under $b'_1$, $i$ is matched only after $m^\star$ or not at all. The history before the preceding period does not depend on $b'$. By induction, the availability sets coincide in both runs up to $m^\star$, since at each earlier copy $i$ is selected in neither run, so both select the same alternative. At $m^\star$, $i$ is selected under $b'_2$, and under $b'_1$ its value $r_i(1-g(b'_1))\ge r_i(1-g(b'_2))$ while the alternatives are identical, so it is selected under $b'_1$ too, a contradiction.

\subsection{Proof of Lemma~\ref{Le_8}}\label{app:Le8}
Define $b_2$ and $b_1$ as in the sketch. By Lemma~\ref{Le_7}, if $i$ is matched in $a'(j')$ under $b'$ then it is matched (no later) under every smaller $b'$, and if it is matched early enough to return by $\tau(j')$ then this remains true for every smaller $b'$. So the two sets are intervals containing $0$ (or empty), which gives the three regions.

\emph{Part (1).} For $b'\in(b_2,1]$, $i$ is unmatched in $a'(j')$, as it is in the run $(1,1)$. By induction both runs select the same products at every copy up to $j'$ (with identical returns), so $W_m(1,b')=W_m(1,1)$ and $u_c^{j'}(b')=u_c^{j'}(1)$.

\emph{Part (3).} For $b'<b_1$, $i$ is matched at a copy $m'$ no later than some $m^\star$ with $\tau(j')-\tau(m^\star)\ge l$, so it has returned by $\tau(j')$.

\emph{Part (2).} For $b'\in(b_1,b_2)$, let $t(z)$ be the copy of $a'(j')$ matched to $i$ under $(1,b')$. The runs $(1,1)$ and $(1,b')$ coincide before $t(z)$. We show $W_m(1,1)\setminus\{i\}\subseteq W_m(1,b')$ for all copies $m$ from $t(z)$ to $j'$. It holds at $t(z)$. In $(1,1)$, $i$ has value $0$ in both periods and is never selected, so the product $x$ selected at $m$ in $(1,1)$ satisfies $x\ne i$ and, by induction, $x\in W_m(1,b')$. If some $z'\ne i$ were available in both runs at $m$, skipped in $(1,1)$ and selected in $(1,b')$, the identical values and priorities of $x$ and $z'$ in both runs would contradict the preference for $x$. Since $i$ has not returned by $\tau(j')$, $\tau(t(z))\ge\tau(j')-l+1$, so every product returning between $t(z)$ and $j'$ was matched before $t(z)$, where the runs coincide. Returns are identical, and the containment persists. At $j'$ the best alternative in $(1,b')$ is therefore at least that in $(1,1)$, so $u_c^{j'}(b')\le u_c^{j'}(1)$, including under the conventions \eqref{eq_uc}.

\subsection{Proof of Lemma~\ref{Le_9}}\label{app:Le9}
Let $Y$ be the quantity inside the expectation and $x=u_c^{j'}(1)$. We decompose $\mathbb E[Y]$ over the three regions of $b'$ given by Lemma~\ref{Le_8}. Any region of zero probability, which happens when $b_1=0$, $b_1=b_2$ or $b_2=1$, is omitted from the decomposition, since its contribution to $\mathbb E[Y]$ is zero, and its contribution to $f_g(b_1,b_2,x)$ is zero as well. In particular, we condition on Region B, and divide by $b_2-b_1$, only when $b_2>b_1$.

\emph{Region A ($b'>b_2$, probability $1-b_2$).} By Lemmas~\ref{Le_5}(1) and~\ref{Le_8}(1), $\mathbb E[\theta_{j'}]\ge r_i(1-g(x))$, and by Lemma~\ref{Le_5}(2), $\mathbb E_b[\sum_s\lambda_{i,s}]\ge r_i\int_0^xg=r_iI(x)$.

\emph{Region B ($b'\in(b_1,b_2]$, probability $b_2-b_1$).} By Lemma~\ref{Le_6}, $\mathbb E[\sum_s\lambda_{i,s}\mid B]\ge\frac{r_i}{b_2-b_1}\int_{b_1}^{b_2}g=\frac{r_i}{b_2-b_1}(I(b_2)-I(b_1))$. By Lemma~\ref{Le_5}(1), which holds for every $b'$, $\theta_{j'}(b,b')\ge r_i(1-g(u_c^{j'}(b')))$, and by Lemma~\ref{Le_8}(2), $u_c^{j'}(b')\le x$. Since $g$ is increasing, $\mathbb E[\theta_{j'}\mid B]\ge r_i(1-g(x))$.

\emph{Region C ($b'\le b_1$, probability $b_1$).} By Lemma~\ref{Le_5}, $\mathbb E[Y\mid C]\ge r_i\big(1-g(u)+I(u)\big)\ge r_im(g)$ with $u=u_c^{j'}(b')$.

Summing the regions with their probabilities gives $\mathbb E[Y]\ge r_if_g(b_1,b_2,x)$. Lemmas~\ref{Le_5} to~\ref{Le_8} use only that $g$ is continuous and strictly increasing with $g(1)=1$, which is why the bound holds for every admissible $g$.

\subsection{Continuous time}\label{app:continuous}
In the continuous-time unit-demand model, arrivals $1,\dots,n$ come at real times $0<t_1<t_2<\dots<t_n$, every product has the common duration $d>0$, and a unit used at time $t$ is busy during $[t,t+d)$ and available again from time $t+d$. Arrivals $j<j'$ \emph{conflict} if $t_{j'}-t_j<d$, i.e.\ a unit used by $j$ is still busy when $j'$ arrives. Periodic reranking redraws all ranks at the start of every period $((a-1)d,\,ad]$, $a\in\mathbb Z^+$, and the benchmark is the LP relaxation with one constraint $\sum_{j:\,t_j\in(t-d,t]}x_{ij}\le c_i$ for every product $i$ and every $t\in\mathbb R$.

\begin{lemma}
\label{lem:continuous}
For every finite continuous-time instance there are an integer $L\ge1$ and an instance of our model with duration $l=L$ and unit demands, with the same products and the same arrivals in the same order together with extra arrivals that have no neighbors, such that
(i) two arrivals lie in the same reranking period in one instance if and only if they do in the other, and
(ii) two arrivals conflict in one instance if and only if they do in the other.
Consequently, the two instances have the same feasible allocations and LP relaxations with the same optimal value, and for every realization of the ranks, \IRA{} and \URNB{} make the same decisions on both instances.
\end{lemma}
\begin{proof}
If $n=0$, the discretization is immediate, since the discrete instance with $L=1$ and no arrivals has the required properties, so assume $n\ge1$. Let $\Delta>0$ be the smallest of the positive numbers $t_{j'}-t_j$ for $j<j'$ and $d-(t_{j'}-t_j)$ for $j<j'$ with $t_{j'}-t_j<d$. This finite set is nonempty whenever $n\ge2$. If $n=1$, it is empty, and we set $\Delta:=d$, so that the statements below about pairs of arrivals hold vacuously. Choose an integer $L$ with $\delta:=d/L<\Delta$, and give arrival $j$ the integer time $\tau_j:=\lceil t_j/\delta\rceil\ge1$. Every integer time in $[1,\tau_n]$ that is not of this form receives an extra arrival with no neighbors.

 If $j<j'$, then $t_{j'}/\delta-t_j/\delta>1$, so $\tau_{j'}>\tau_j$.

 The discrete period of time $\tau$ is $\lceil\tau/L\rceil$, and $\lceil\lceil y\rceil/L\rceil=\lceil y/L\rceil$ for every real $y$ and integer $L\ge1$. Hence $\lceil\tau_j/L\rceil=\lceil t_j/d\rceil$, which is the index of the continuous period $((a-1)d,ad]$ that contains $t_j$, and (i) follows.

 Let $j<j'$. If $t_{j'}-t_j\ge d$, then $t_{j'}/\delta\ge t_j/\delta+L$ and $\tau_{j'}\ge\lceil t_j/\delta+L\rceil=\tau_j+L$, so the two arrivals do not conflict in the discrete instance either. If $t_{j'}-t_j<d$, then $t_{j'}-t_j\le d-\Delta<d-\delta$ by the choice of $\Delta$, so $t_{j'}/\delta<t_j/\delta+L-1$ and $\tau_{j'}\le\tau_j+L-1$, and the two arrivals conflict in the discrete instance. This proves (ii).

 Fix a product $i$. In both instances, the arrivals counted by one window constraint, $\{j:t_j\in(t-d,t]\}$ or $\{j:\tau_j\in[s,s+L-1]\}$, conflict pairwise. Conversely, every set $C$ of pairwise conflicting arrivals lies in one window of each kind, namely in $(t-d,t]$ with $t=\max_{j\in C}t_j$, and in $[s,s+L-1]$ with $s=\min_{j\in C}\tau_j$. Since $x\ge0$, a window constraint for a set that lies in a larger window is implied by the constraint of that window, and the extra arrivals have no edges. So both LP relaxations are equivalent to the same system, one constraint for each maximal set of pairwise conflicting arrivals, and by (ii) these sets are the same in both instances. The same argument with integral $x$ shows that the feasible allocations coincide.

 At each arrival, \IRA{} and \URNB{} use only the order of arrivals, the start of each reranking period, and which units are busy, and the number of busy units of $i$ at arrival $j'$ is the number of earlier allocations of $i$ to arrivals that conflict with $j'$. By (i) and (ii) these data agree in both instances, and the extra arrivals have no neighbors and are never served. Ranks are redrawn at the start of every period in both instances, and a period that contains only extra arrivals draws ranks that are never used, which does not change the distribution of the ranks used by the real arrivals.
\end{proof}

Hence every guarantee proved in this paper for \IRA{} and \URNB{} with unit demands holds in the continuous-time model. The same proof works if periods are taken as $[(a-1)d,ad)$, with $\tau_j:=\lfloor t_j/\delta\rfloor+1$ in place of $\lceil t_j/\delta\rceil$.

\end{document}